\documentclass[superscriptaddress, onecolumn]{revtex4-2}

\usepackage{graphicx}
\usepackage{geometry}
\usepackage{multirow}
\usepackage{lipsum}
\usepackage{tcolorbox}
\usepackage{bm}
\usepackage{xr}
\usepackage{float}
\usepackage{amsmath}
\usepackage{amssymb}
\usepackage{amsthm}
\usepackage{amsfonts}
\usepackage{booktabs}
\usepackage{longtable}
\usepackage{xcolor}
\usepackage{multibib}
\usepackage{hyperref}
\usepackage{soul}
\usepackage{cleveref}
\usepackage{minitoc}
\usepackage[normalem]{ulem}
\usepackage{xspace}
\usepackage{algorithm}
\usepackage{algpseudocode}
\usepackage{listings}
\usepackage[inline]{enumitem}

\newcites{SM}{References}

\begin{document}

\author{Aleix Bassolas}
\affiliation{Big Data \& Data Science Unit, Eurecat, Centre Tecnològic de Catalunya, Barcelona, Spain}
\author{Jordi Martín-Oriol}
\affiliation{Department of Geography, Universitat Autònoma de Barcelona, Barcelona, Spain}
\author{Julian Vicens}
\affiliation{Big Data \& Data Science Unit, Eurecat, Centre Tecnològic de Catalunya, Barcelona, Spain}

\title{Awareness and willingness to use autonomous vehicles: Sociodemographic and behavioural inequalities in the Barcelona metropolitan region}
\begin{abstract}
The expected gains of autonomous vehicles in safety, efficiency and emissions depend as much on public acceptance as on the technology itself. Yet acceptance is not evenly distributed: it reflects sociodemographic, spatial and cultural differences. We analyse perceptions of autonomous vehicles in the Integrated Metropolitan Mobility System of Barcelona using the 2024 Weekday Mobility Survey with about 4,900 respondents. We examine awareness of autonomous vehicles and willingness to use them by combining classification trees, generalised linear models, and a multilevel analysis of individual heterogeneity and discriminatory accuracy (MAIHDA). The results indicate that around 60\% of respondents had never heard of autonomous vehicles, with awareness lowest among women and residents with lower educational attainment. Awareness is only weakly related to acceptance, which is more strongly associated with age, positive public transport perception, and tech openness. Our results suggest that, without deliberate policy action, early adoption may concentrate among residents already well served by public transport, digitally engaged and university-educated, rather than among older, car-dependent residents with lower educational attainment. Closing these gaps will require targeted outreach, trust-building and inclusive service design, not information campaigns alone.
\end{abstract}

\maketitle

\noindent\textbf{Highlights}
\begin{itemize}
\item Awareness of autonomous vehicles in Barcelona remains low, especially among women.
\item Public transport users and digitally engaged residents show higher AV acceptance.
\item Awareness and acceptance of autonomous vehicles are associated with different factors.
\item Sociodemographic gaps compound additively rather than synergistically.
\item Without targeted policy, AVs may first reach residents already best served by public transport.
\end{itemize}


\section{Introduction}

Connected, cooperative, and autonomous mobility (CCAM) represents one of the more disruptive paradigms in today's mobility ecosystem \cite{golbabaei2021role, zhao2020enhanced}. The integration of autonomous vehicles could provide an overall optimisation of traffic efficiency and a reduction of related emissions \cite{neufville2022potential, maciejewski2018congestion} and have the potential to transform road safety by mitigating human error, which is responsible for a significant amount of traffic incidents \cite{szHucs2022road}. In smart cities, they could improve last-mile access to public transport \cite{moorthy2017shared} and mobility equity \cite{beyazit2024rescuing}. However, it has been identified that the success of these technologies relies on the combination of technological maturity \cite{ferreira2019cooperative}, ethical dilemmas \cite{dogan2020ethical}, regulations \cite{almaskati2024convergence} and social context \cite{fleming2018social}.

Adopting autonomous vehicles requires technological progress \cite{lin2018architectural,centenaro2021safety,goransson2023factors}, yet it is also entangled with the multidimensional phenomenon of social acceptance. Previous research on the adoption of transportation technology has shown that sociodemographic, geographic and cultural factors condition behaviours, attitudes, and preferences of citizens towards mobility technologies along with regulation environments \cite{klinger2016moving,westin2018importance,convery2019determinants,masoumi2019discrete,goransson2023factors}. Characteristics such as age, gender or education often interact with factors such as car dependence \cite{vij2013incorporating,roos2020sociodemography} or public transportation accessibility \cite{djurhuus2014individual,de2025effect} to condition acceptance of transportation modes and technologies. Similarly, government policies and perceptions also influence user willingness to change mobility choices \cite{ahanchian2019analyzing}. Thus, acceptance of autonomous mobility must be framed within social, spatial, and cultural contexts.

Beyond the required technological advancements related to sensory processing \cite{bastos2021overview} and artificial intelligence \cite{muhammad2020deep}, social perception towards these technologies and acceptance is a crucial factor to ensure their widespread adoption \cite{adnan2018trust,wintersberger2018fostering}. Safety perceptions and confidence in their operability \cite{othman2021public,lee2022public} are essential ingredients that shape the use of these emergent technologies, while the public also voices broader concerns, such as job losses in driving occupations \cite{pettigrew2018potential}.  Previous studies have evidenced that acceptance varies significantly across sociodemographic collectives \cite{nordhoff2018acceptance,park2021adopting} and urban contexts. Understanding how these attitudes vary across social contexts is thus crucial to inform inclusive system design \cite{drewitz2020towards} and to frame communication strategies that address acceptance gaps \cite{miller2022understanding}.

The analysis of mobility patterns, mode usage and adoption of new technologies usually relies on behavioural surveys, mobility patterns analysis and statistical models to assess how sociodemographic, geographical and contextual factors condition transport decisions. In parallel, intersectional approaches \cite{yuan2023intersectionality} have acquired increasing importance as they can grasp how the interaction between variables have a distinct impact on outcomes \cite{roberts2019between}. The usual approaches include linear and non-linear regression models and user-segmentation \cite{pan2024segmenting,balcioglu2024evolving}. In relation to the adoption of autonomous vehicles and new mobility services, segmentation and statistical analysis have been implemented \cite{wang2019risk,carteni2020acceptability,menon2020statistical,zhang2023review,chen2022state}.

This paper examines which residents are more aware of and more willing to use autonomous mobility services, and what this implies for a city's mobility and equity goals. To do so, we analyse data from the Weekday Mobility Survey (EMEF, from its Catalan acronym \cite{EMEF}), which covers the Integrated Metropolitan Mobility System of Barcelona (SIMMB, from its Catalan acronym), to assess the awareness, acceptance and expected benefits of autonomous vehicles among the SIMMB residents. We combine individual characteristics related to sociodemographics, mobility habits, and infrastructure satisfaction with a set of questions on autonomous vehicles incorporated into the 2024 survey. Using descriptive statistics, correlation analysis, segmentation techniques (CART), generalised linear models, and a multilevel intersectional analysis (MAIHDA), we examine relationships between variables, identify user profiles across perception dimensions, and assess whether sociodemographic gaps are additive or synergistic. The results indicate that awareness of autonomous vehicles remains limited, particularly among women and individuals with lower educational attainment, while acceptance is associated with age, gender, public transport use, and digital engagement. These sociodemographic gaps compound additively rather than synergistically, yet they suggest that autonomous mobility services could reinforce existing mobility inequalities without intervention. The remainder of the paper is organised as follows. Section~\ref{sec:literature_review} reviews the literature related to this research, Section~\ref{sec:data_methods} describes the data and methods and Section~\ref{sec:results} presents the results. Section~\ref{sec:discussion} discusses the findings in the context of previous research and outlines the limitations. Finally, Section~\ref{sec:policy} sets out the policy implications, and Section~\ref{sec:conclusion} provides the final overview.

\section{Literature review}\label{sec:literature_review}

The social acceptance of autonomous vehicles (AVs) has garnered increasing attention alongside their technological advancements and partial deployment. The literature highlights that AV adoption does not uniquely depend on technological maturity, but also on the interaction of psychological, social, cultural, and contextual factors. Previous research has evolved from basic perceptions to more sophisticated analyses that integrate user profiles and cultural and social factors. This review examines three major research directions that include individual psychological determinants, population heterogeneity and cultural influences, and systemic implications of AV deployment.

Early works on the acceptance of AVs highlighted the importance of individual perceptions \cite{kyriakidis2015public,konig2017users}. The combination of online surveys with qualitative interviews \cite{zmud2016consumer} revealed that perceived benefits and safety perceptions were the main correlations of adoption. Still, acceptance levels were moderate, suggesting that more information and knowledge about the technology are crucial for stronger acceptance. Further studies \cite{liu2019public} aligned with the early findings through a trust heuristics approach. The results indicated that social trust directly affects acceptance, and perceived benefits were more important mediators than risks. Through structural equation modelling, the authors evidenced that acceptance is a complex psychological phenomenon driven by cognitive and affective factors. The systematic review in \cite{jing2020determinants}, which analysed around 75 research papers, confirmed this tendency with nuance. Safety, affordability, and risk perception were determinants of acceptance across contexts. Although only a small proportion of studies used behavioural models such as the Theory of Planned Behaviour (TPB) or the Technology Acceptance Model (TAM), the results converged on the importance of subjective perceptions over sociodemographic characteristics.

AV acceptance is not homogeneous across the population. Using attitudinal segmentation, \cite{nielsen2018sceptics} identified three groups (sceptics, indifferent and enthusiasts) that differed in sociodemographic profile, travel behaviour and attitudes towards conventional driving. Enthusiasts tended to be young, male, urban and with higher educational attainment, whereas sceptics were older and more car-dependent. Acceptance also varies across regions and cultures \cite{jing2020determinants}. Although men are commonly found to be more accepting of AVs \cite{nordhoff2018acceptance}, this gap is not universal. A survey in eight European countries found women less willing than men to use AVs in some countries, but similar acceptance across genders in others, with larger gaps in countries with higher GDP and gender equality \cite{torrao2024gender}. In Saudi Arabia, by contrast, women reported higher AV acceptance than men, and prior knowledge of the technology was associated with greater willingness to adopt it \cite{aldakkhelallah2023public}.

Beyond individual acceptance, studies have also addressed the systemic consequences of AV deployment and adoption. Some studies have already highlighted that urban congestion could increase under high-adoption scenarios \cite{zmud2016consumer}. This perspective was further examined in \cite{martinez2024assessing}, which split AV acceptance between private and public transportation. Consistent with other studies, the survey analysis highlighted perceived safety as a determining factor. In the context of sustainable mobility, public transportation users were more prone to adopt autonomous public transport. Interestingly, convenience factors such as time value did not show a significant effect, suggesting that efficiency alone may not be enough to drive adoption. Regarding next steps to enhance AV acceptance \cite{raj2020multicriteria} implemented causal diagrams to identify that standardisation, certification, and improved infrastructure are essential steps to improve user perceptions of these services.

Despite this evidence, little is known about how awareness of autonomous vehicles differs across population groups, or whether awareness and acceptance share the same characteristics. Nor is it clear whether gaps associated with several characteristics are additive or synergistic. To fill this gap, we examine how awareness, acceptance and expected benefits of autonomous mobility vary across sociodemographic and behavioural groups. We focus on three questions: which factors are associated with these perceptions, how they interact, and whether differences between population groups are mainly additive or reflect stronger intersectional effects.
\section{Data and methods}\label{sec:data_methods}

\subsection{Data}\label{subsec:data}

\begin{figure}[!htbp]
\begin{center}
\includegraphics[width=0.5\textwidth]{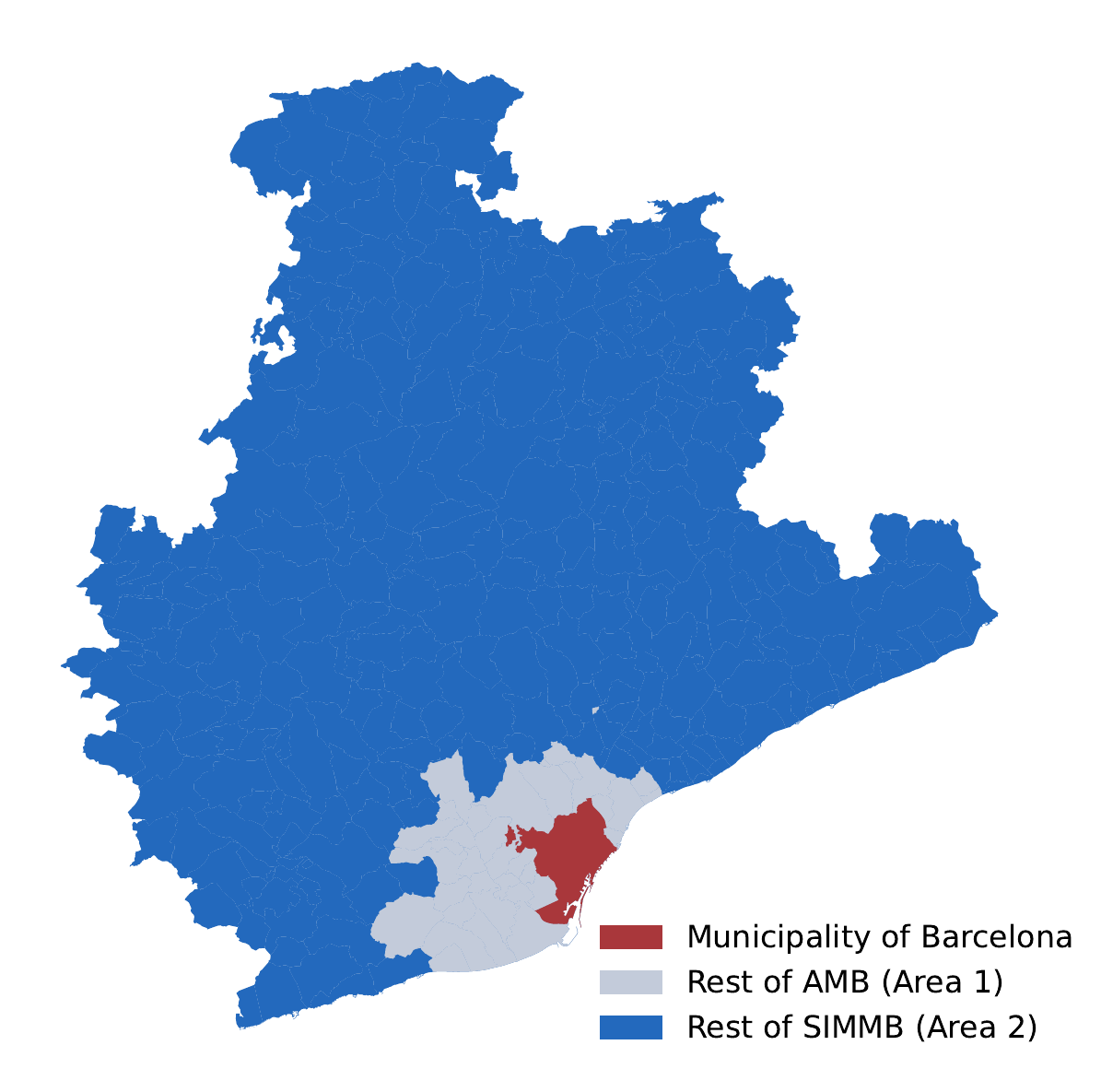}
\end{center}
\caption{\textbf{Integrated Metropolitan Mobility System of Barcelona map.} The SIMMB is the territorial area for which the ATM plans mobility covering 314 municipalities across 12 counties. We divided the region into three areas: in red the municipality of Barcelona, in grey, the rest of municipalities within  the Metropolitan Area of Barcelona (Area 1), and in blue, the rest of the municipalities within the Integrated Metropolitan Mobility System of Barcelona (Area 2). }
\label{fig:map}
\end{figure}

The study area is the Integrated Metropolitan Mobility System of Barcelona, which is the planning area of the Metropolitan Transport Authority (ATM, from its Catalan acronym) (Fig.~\ref{fig:map}). It corresponds to the Barcelona province, which in 2024 comprised 314 municipalities and about five million residents aged 16 and over \cite{idescat,EMEF}. Active modes, mostly walking, account for nearly half of working-day trips in the region. Private vehicles account for about a third and public transport for just under a fifth \cite{EMEF}.

We use data from the EMEF, a large household travel survey of SIMMB residents aged 16 and over. It records respondents' sociodemographic profile: gender, age, education, place of birth and area of residence. It also records their mobility habits: how often they use private and public transport, their satisfaction with public transport infrastructure, and whether they use a bike-and-public-transport mobility app. The 2024 edition was collected in two waves, one in spring and one in autumn. The autumn wave added a dedicated module on autonomous vehicles (AVs), which asked three things:
(i) whether respondents were aware that AVs exist,
(ii) how willing they would be to use five AV-based services (car, taxi, bus, tram and metro),
(iii) which benefits they expected from AV deployment (improved safety, service in areas with poor transport coverage, better accessibility for older and disabled residents, and reduced car dependence). Distinguishing between services matters, because privately owned AVs and shared AV services integrated into public transport differ in their likely effects on congestion, equity of access and sustainability.

Our study sample comprises the 5,757 respondents with complete sociodemographic and mode-use information. Among these, 4,964 have complete information on all explanatory variables. The analytic sample depends on the outcome, as 4,884 respondents gave valid answers to the awareness and acceptance questions, and 4,594 to the four expected-benefits items ("Don’t know" and "No answer" responses are treated as missing).

\begin{table}[!htbp]
\centering
\caption{\textbf{Variables used in the analysis.} Sociodemographic and behavioural variables are used as explanatory variables for each of the three AV perception outcomes.}
\begin{tabular}{p{2.6cm} p{3.4cm} p{8.5cm}}
\hline
\textbf{Group} & \textbf{Variable (code)} & \textbf{Levels or construction} \\
\hline
Sociodemographic & Gender (S01) & Woman, man \\
 & Age (S02) & 16--29, 30--44, 45--64, 65+ \\
 & Education (S04) & No formal, primary, secondary, higher \\
 & Birth place (S03) & Catalonia, rest of Spain, other countries \\
 & Residence (CAMB) & BCN, Area 1 (rest of AMB), Area 2 (rest of SIMMB) \\
\hline
Behavioural & Car usage (V08\_4) & Frequency of use as a driver, from 0 (never) to 7 (daily or almost daily) \\
 & PT usage (V08\_8) & Frequency of public transport use, from 0 (never) to 7 (daily or almost daily) \\
 & PT rating (V07A--C) & Average of three 0--10 evaluations of public transport, quintiles in CART \\
 & App adoption (V30, V31B) & Low, mid, high \\
 & Tech openness (V31A) & Evaluation of the implementation of the app (0--10), quintiles in CART \\
\hline
AV perception & Awareness (V32\_W2) & No (0), yes (1) \\
 & Acceptance (V33) & Average willingness to use AVs (0--10) across five modes \\
 & Expected benefits (V34) & Average agreement (0--10) with four statements on AV benefits \\
\hline
\end{tabular}
\label{tab:variables_main}

\vspace{0.3cm}
\footnotesize{AV = Autonomous Vehicle, PT = Public Transport, BCN = municipality of Barcelona, AMB = Metropolitan Area of Barcelona, SIMMB = Integrated Metropolitan Mobility System of Barcelona.}
\end{table}

Table~\ref{tab:variables_main} lists the variables used in the analysis, organised into three groups: sociodemographic, behavioural and autonomous vehicle (AV) perception variables. Sociodemographic variables describe respondents' background and characteristics. Behavioural variables capture travel behaviour, perceptions of public transport, adoption of a mobility app providing information on public transport and bike-sharing, and openness to technology, measured by the evaluation of the app's implementation. Public transport ratings are averaged across their items. The GLMs use this average and the app evaluation score on their original 0--10 scale, whereas the decision trees use them categorised into quintiles. In the trees, ordinal variables enter as ordered levels, so each split is a threshold on the scale, whereas nominal variables enter as one-hot encoded indicators. Autonomous vehicle (AV) perception variables capture respondents' views of AVs and are organised into three outcomes: awareness (binary), acceptance (0--10), and expected benefits (0--10). Acceptance is the average willingness to use the AV services, overall and separately for road-based and rail-based services, and expected benefits is the average agreement with the four benefit statements.  All four composite outcomes show high internal consistency (Cronbach’s $\alpha$: $0.935$ overall acceptance, $0.947$ road-based acceptance, $0.921$ rail-based acceptance, $0.836$ expected benefits), supporting their construction as single averaged scores. Appendix \ref{appendixA} describes the question wording, the coding of each variable and the construction of the composite scores.

To assess representativeness, we compare the full and analytic samples with weighted EMEF estimates for the resident population using census-calibrated population weights (Table \ref{tab:representativeness}). The sample closely matches the population by gender, age, education, and area of residence (Barcelona city, the rest of the Metropolitan Area of Barcelona, and the rest of the SIMMB). However, it under-represents residents born abroad, who make up 17\% of the sample against 26\% of the population. Respondents are also slightly more car-oriented than the population as a whole: they drive more often and use public transport somewhat less.

\subsection{Methods}\label{sec:methods_summary}

We combine three complementary methods to study awareness, acceptance and expected benefits of autonomous vehicles. Nominal variables (gender, birth place, residence) are coded as dummies and ordinal predictors are entered as numeric scores (z-standardised in the GLMs). 

To identify respondent profiles, we grow a separate classification and regression tree (CART) for each outcome \cite{cubells2024traffic,xian2025gender}: a classification tree for awareness (binary) and regression trees for acceptance and expected benefits. We fit trees on the full analytic sample with a minimum terminal node size of 30 samples and no maximum depth, and prune them with a fixed cost-complexity parameter $\alpha = 0.001$. We interpret each terminal node as a respondent profile, with all individuals in the same leaf sharing a profile label. We use no held-out test set, and Appendix \ref{appendixB} reports bootstrap checks of the stability of the root split and of the leaf partition.

To quantify the direction and significance of each association while controlling for the others, we also relate each outcome to the sociodemographic and behavioural predictors using generalised linear models (GLMs) \cite{bauer2021intersectionality,misra2024methods}. Models include all main effects and pairwise interactions, operationalising intersectionality through statistical interaction terms where nominal variables are coded relative to a reference category. We model awareness with a binomial logit GLM and acceptance with a Gaussian identity-link GLM. We report coefficients with 95\% confidence intervals and treat $p < 0.05$ as significant.

As a robustness check on the pairwise-interaction approach, we use multilevel analysis of individual heterogeneity and discriminatory accuracy (MAIHDA) \cite{bauer2021intersectionality,merlo2018multilevel}, which examines how much outcome variation lies between groups defined by the combination of individual characteristics. Strata are the cross-classification of gender, age group, place of birth and education, which yields 87 non-empty strata out of a theoretical maximum of $2 \times 4 \times 3 \times 4 = 96$. For each outcome, we fit three nested random-intercept models by restricted maximum likelihood (REML), with respondents nested within strata. The empty model provides the baseline variance partition coefficient (VPC), which represents the share of outcome variance lying between strata. The second model adds the four sociodemographic variables as fixed effects, while the third also includes four behavioural controls (public transport usage, mobility-app adoption, public transport rating and tech openness). All outcomes are modelled with Gaussian errors, a linear probability specification for binary awareness, so VPCs are expressed on the observed scale of each outcome. We report the VPC and the proportional change in variance (PCV) relative to the empty model. The PCV represents the share of the baseline between-strata variance explained by additive effects, while the VPC of the main-effects model captures the remaining between-strata variance, which may reflect non-additive intersectional effects.

\section{Results}\label{sec:results}

This section examines the factors associated with perceptions of autonomous mobility services. We first provide an overview of how awareness and acceptance vary across sociodemographic groups and mobility behaviours. We then analyse each outcome in greater detail using CART segmentation, multivariate regression models and MAIHDA models to identify the profiles and characteristics most strongly associated with autonomous vehicle perceptions.

\subsection{Patterns across sociodemographic and behavioural factors}\label{sec:results_overview}

\begin{figure}[!htbp]
\begin{center}
\includegraphics[width=0.8\textwidth]{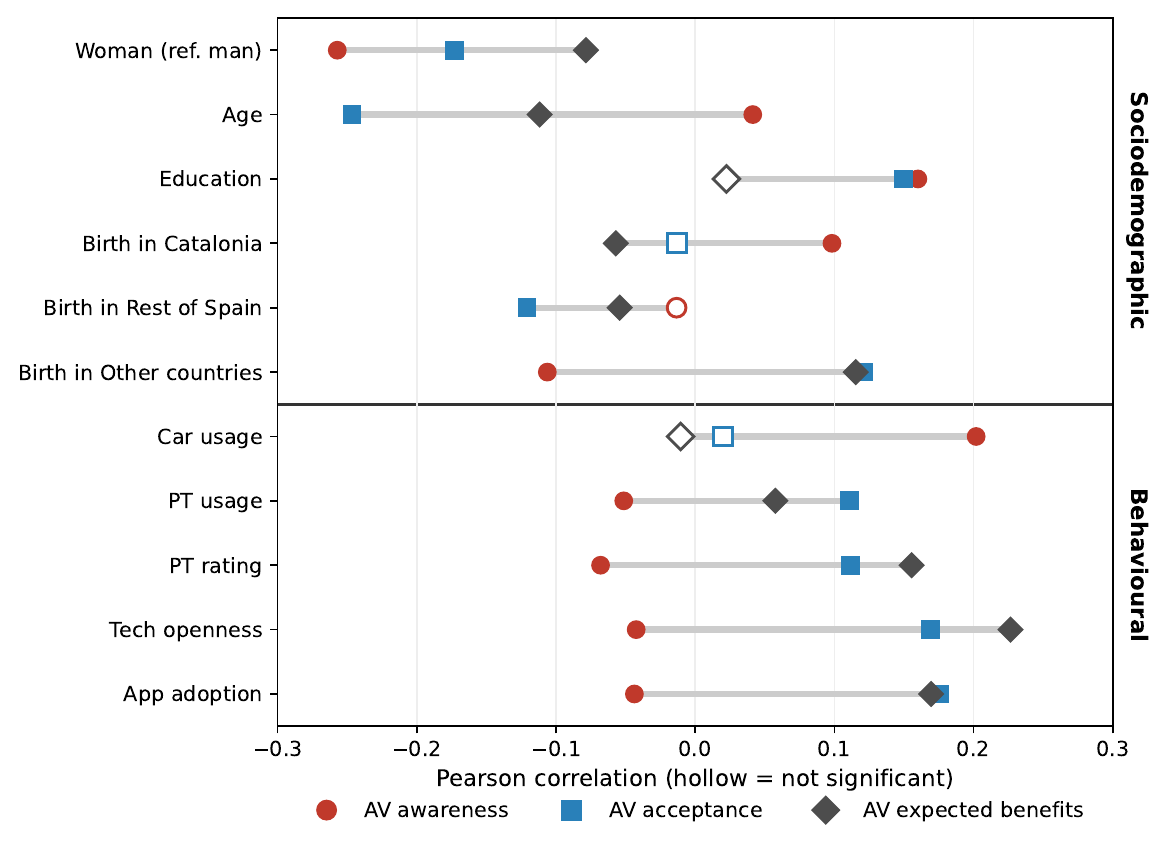}
\end{center}
\caption{\textbf{Correlation between sociodemographic and behavioural variables and autonomous vehicle perceptions.} Pearson correlation coefficient between sociodemographic characteristics (gender, age, birthplace, education, and place of residence) and behavioural score and autonomous vehicle perceptions: awareness, acceptance, and expected benefits. Significant correlations are indicated as $p < 0.05$.}
\label{fig:correlations_autonomous}
\end{figure}

The distributions of responses to the autonomous vehicle questions (Figs. \ref{fig:autonomous} and \ref{fig:sociodemographics_autonomous}) show that around 60\% of respondents have not heard of these services, while around 40\% are aware. Willingness to use differs by type of service: road services with more interaction with traffic receive lower scores ($3.8$ out of $10$) than rail-based systems ($5.5$). The higher willingness for metro is expected, since driverless lines already operate in Barcelona. Among the expected benefits, respondents agree least with accident reduction, which may reflect safety concerns, and most with better accessibility for older and disabled residents and with encouraging car sharing. Awareness is only weakly correlated with the willingness and benefit items ($r\leq0.14$), far below the correlations among the willingness and benefit items, which are around $0.4$ or higher (Fig. \ref{fig:av_items_correlation}).

We assess the association between sociodemographic and behavioural characteristics and the three dimensions of autonomous vehicle perceptions through their pairwise correlations (Fig.~\ref{fig:correlations_autonomous}). Awareness and acceptance vary clearly across sociodemographic groups, whereas expected benefits show weaker correlations with all of them ($|r| \leq 0.12$).
Gender shows the strongest association with awareness, with women reporting lower awareness ($r = -0.26$) and willingness to use autonomous services ($r = -0.17$). The difference is much milder for expected benefits ($r = -0.08$). Age shows different patterns across dimensions. Acceptance declines steadily with age ($r = -0.25$), with respondents over 64 reporting the lowest willingness to use autonomous services. Awareness, in contrast, is almost uncorrelated with age ($r = 0.04$) because the relationship is non-monotonic. The distributions show that awareness peaks among respondents aged 30–64 and is lowest among those aged 16–29 and those over 64. This divergence suggests that awareness of the technology is not necessarily linked to acceptance. Birthplace shows a similar contrast. Respondents born in Catalonia report higher awareness ($r = 0.10$). In comparison, those born outside Spain report lower awareness ($r = -0.11$) but a greater willingness to use the services and higher expected benefits ($r = 0.12$ for both). Education shows the most consistent pattern: it is positively correlated with both awareness ($r = 0.16$) and acceptance ($r = 0.15$), but not with expected benefits. Place of residence is only marginally associated with any of the three dimensions ($|r| \leq 0.07$). Statistical significance of group differences by gender, age and education across all three outcomes is reported in Figs. \ref{fig:test_v32}–\ref{fig:test_v34}.

Behavioural variables show distinct associations with the three AV perception dimensions (Fig.~\ref{fig:correlations_autonomous}). Car usage is the only behavioural variable positively associated with awareness ($r = 0.20$). In contrast, the remaining variables (public transport usage and rating, tech openness and app adoption) are weakly and negatively correlated with it ($r = -0.04$ to $-0.07$). Acceptance and expected benefits show the opposite pattern, as they are positively correlated with all four variables ($r = 0.06$ to $0.23$) but not with car usage ($r = 0.02$ and $-0.01$). Tech openness and app adoption are the strongest behavioural correlates of acceptance ($r = 0.17$ and $0.18$) and expected benefits ($r = 0.23$ and $0.17$), followed by public transport rating. Thus, frequent drivers are more aware of autonomous vehicles, but not more willing to use them or more convinced of their benefits. Expected benefits contrast with the other variables, as they have weaker associations with sociodemographic variables than with behavioural ones. These results are based on bivariate comparisons and may be affected by confounding factors.

\subsection{Awareness of autonomous vehicles}\label{sec:results_awareness}

\begin{figure}[!htbp]
\begin{center}
\includegraphics[width=0.8\textwidth]{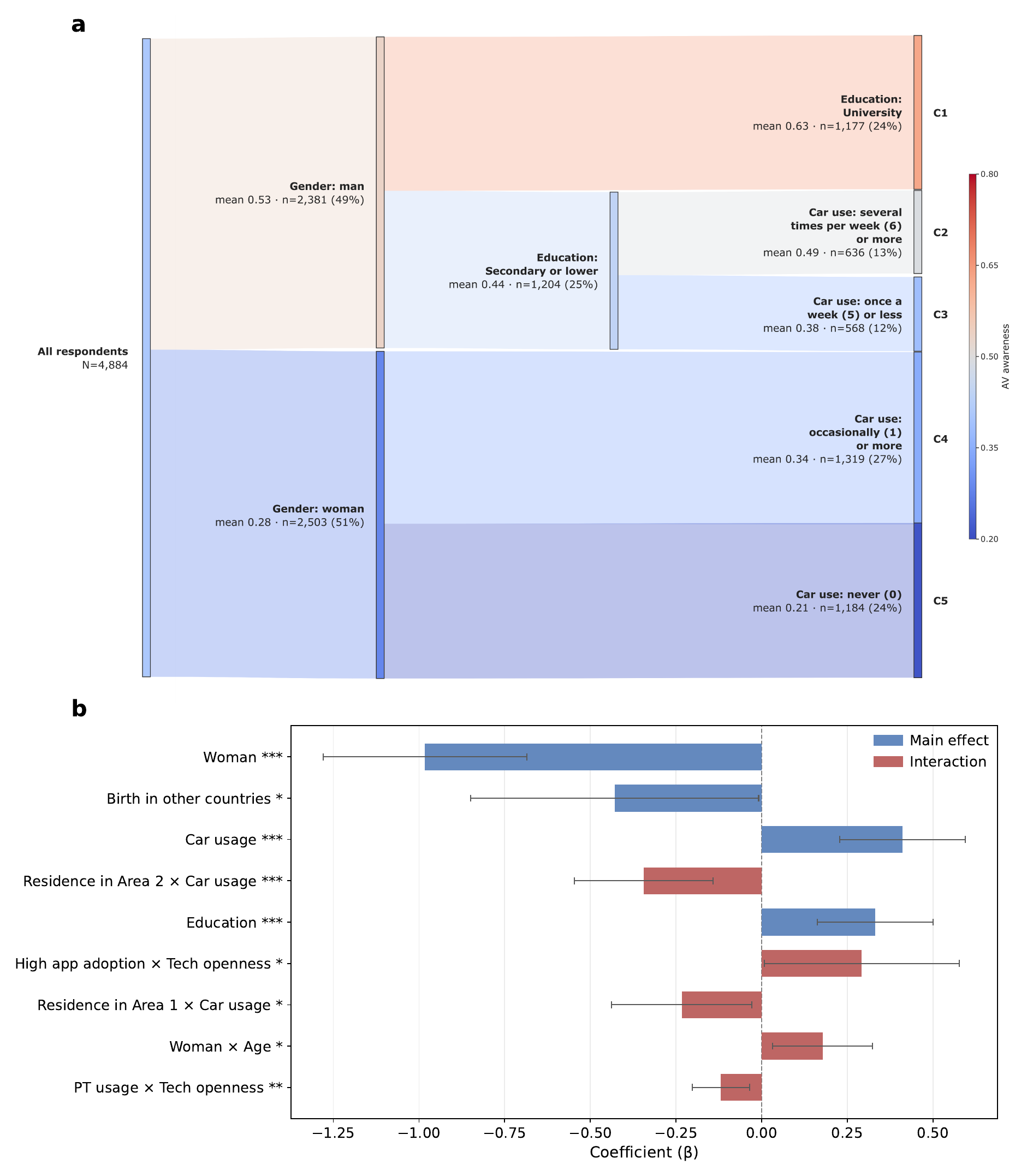}
\end{center}
\caption{\textbf{CART and GLM analysis of awareness of autonomous mobility services.} \textbf{a} Classification tree splitting the sample into five clusters (C1–C5) based on sociodemographic and behavioural variables. Link width is proportional to the number of respondents and colour to the mean awareness. \textbf{b} Coefficients ($\beta$) of the sociodemographic and behavioural GLM, with confidence intervals, ordered by absolute magnitude. Blue bars are main effects and red bars are interactions. Only significant terms are shown (* $p<0.05$, ** $p<0.01$, *** $p<0.001$).}
\label{fig:profiles_v32}
\end{figure}

To examine how sociodemographic and behavioural factors interact in association with AV perceptions, we use classification and regression trees (CART) to identify the main correlates of each outcome and the respondent profiles they define. Fig.~\ref{fig:profiles_v32}\textbf{a} shows the resulting segmentation for awareness. The tree first splits on gender and then on education, with car use further refining the groups. Gender produces the first split, with 28\% of women being aware of AVs compared with 53\% of men. Among women, the next split is car use: 34\% of women who use a car at least occasionally are aware of AVs, compared with 21\% of those who never use one. Among men, education is the next split. University-educated men form the most aware group (63\%), more than twice the share among women with any educational level. Men without a university degree show moderate awareness (44\%), and car use further separates this group, with car users more aware than non-users. Even so, these men remain less aware than university-educated men, whether or not they use a car. Awareness therefore ranges from 21\% among women who never use a car to 63\% among university-educated men, a threefold gap.

We complement the CART profiles by estimating multivariate regression models including both sociodemographic and behavioural variables, as well as their interactions (Fig.~\ref{fig:profiles_v32}\textbf{b}). Overall, the results confirm the segmentation patterns while providing additional insight into the role of interaction effects across the different dimensions of autonomous mobility perceptions.
The regression results corroborate the dominant role of sociodemographic characteristics, particularly gender and educational attainment, alongside car usage. The positive interaction between age and gender (women) indicates that awareness increases more strongly with age among women than would be expected from their individual effects. In contrast, the negative interaction between car usage and residence in the metropolitan periphery (Area 2) indicates that car use is a weaker predictor of awareness outside Barcelona. A possible explanation is that car use in the periphery reflects limited public transport supply rather than a preference or behavioural orientation.

\subsection{Willingness to use autonomous vehicles}\label{sec:results_acceptance}

\begin{figure}[!htbp]
\begin{center}
\includegraphics[width=0.8\textwidth]{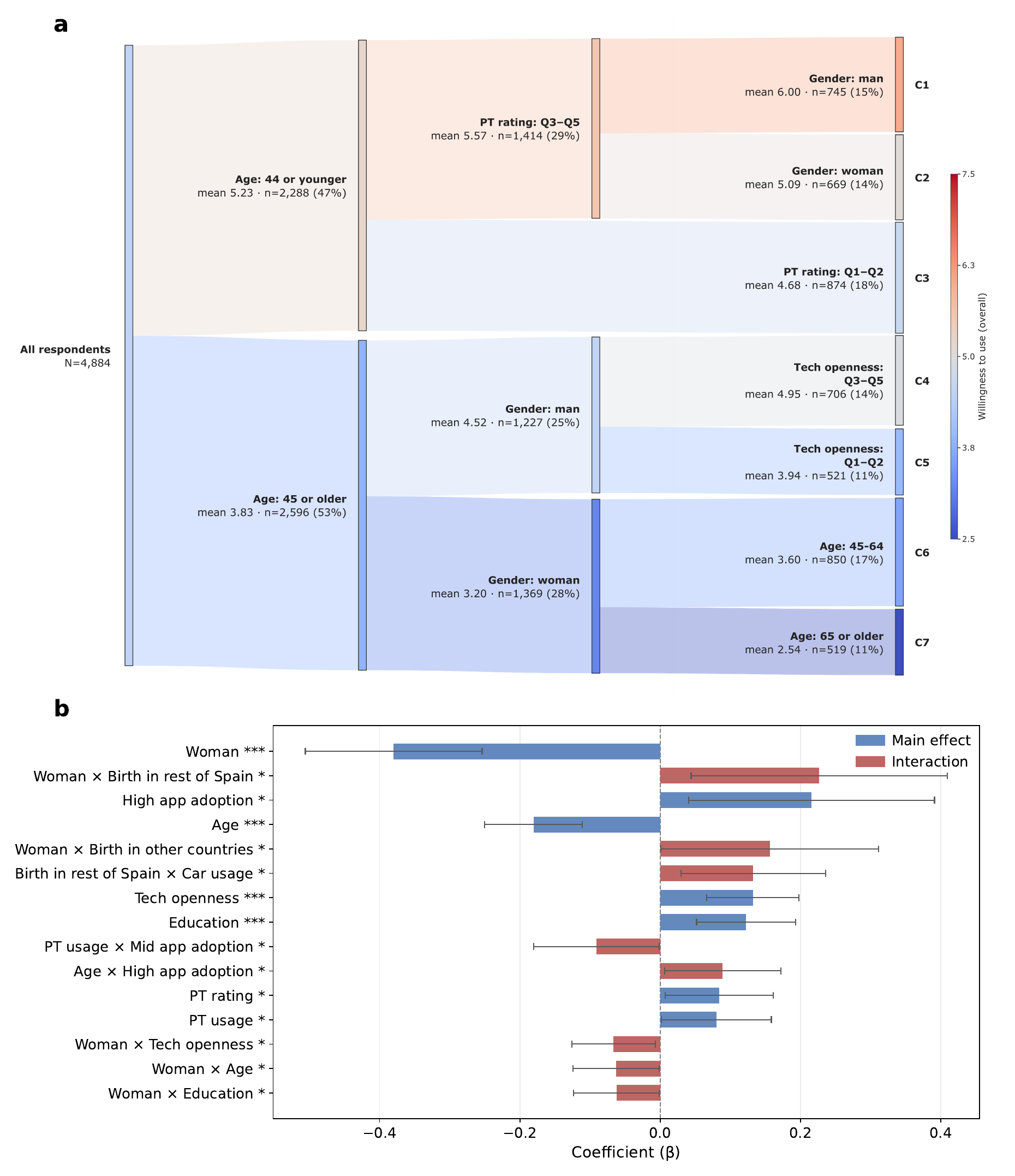}
\end{center}
\caption{\textbf{CART and GLM analysis of autonomous mobility service acceptance.} \textbf{a} Regression tree splitting the sample into seven clusters (C1–C7) based on sociodemographic and behavioural variables. Link width is proportional to the number of respondents and colour to the mean acceptance. \textbf{b} Coefficients ($\beta$) of the sociodemographic and behavioural GLM, with confidence intervals, ordered by absolute magnitude. Blue bars are main effects and red bars are interactions. Only significant terms are shown (* $p<0.05$, ** $p<0.01$, *** $p<0.001$).}
\label{fig:profiles_v33}
\end{figure}

In contrast to awareness, the segmentation structure for acceptance (Fig.~\ref{fig:profiles_v33}\textbf{a}) reveals a more complex and heterogeneous pattern, combining sociodemographic and behavioural variables. Age is the primary splitting factor, distinguishing higher acceptance among respondents younger than 45 (mean = $5.23$ on a 0-10 scale) from older groups (mean = $3.83$). Gender further differentiates these groups, with men showing the highest acceptance levels among older age groups. The final splits are related to public transport rating and tech openness depending on age. Among respondents younger than 45, higher public transport rating is associated with higher acceptance regardless of gender. This contrasts with the awareness segmentation, where car usage plays a pivotal role. Among older male respondents, the importance of digital tools emerges as a key factor associated with acceptance. In fact, their acceptance is higher than that of young respondents who are less satisfied with public transport. Overall, young men with high public transport ratings show the highest acceptance of autonomous technologies, more than double that of the lowest-acceptance segment (women older than 64).

We also ran an additional analysis, splitting acceptance into road and rail services, to assess whether public transport rating and usage are primarily associated with rail-based systems (Figs. \ref{fig:profiles_v33_road} and \ref{fig:profiles_v33_rail}). Results for on-road services remain very similar to overall acceptance. In contrast, the segmentation for rail-based autonomous services is more strongly associated with public transport-related variables. In particular, the group with the highest acceptance corresponds to young men with high levels of public transport usage and positive evaluations of the system.

The multivariate regression results indicate that both sociodemographic and behavioural factors remain significant and consistent with the CART segmentation. The regression results highlight the central role of interaction effects involving gender appearing in five out of the eight significant interaction terms (Fig. \ref{fig:profiles_v33}\textbf{b}). In particular, the negative interaction between women and age indicates that acceptance declines more steeply across age groups for women. Together with the positive age-by-gender interaction found for awareness, this suggests that age relates differently to awareness and acceptance among women. Awareness increases more with age, whereas acceptance declines more steeply. Similarly, the negative interaction between women and the openness to digital tools suggests that the positive association with technological engagement is weaker among women. By contrast, a positive interaction between women and being born in Spain outside Catalonia points to heterogeneous patterns within the female population. These findings reinforce the interpretation of acceptance as an intermediate dimension related to both individual characteristics and levels of engagement with mobility and technological systems.

We report the same analysis for expected benefits in Fig. \ref{fig:profiles_v34} and the detailed interaction effects in Figs. \ref{fig:interactions_v32}-\ref{fig:interactions_v34}. The results for the expected benefits are dominated by behavioural factors in contrast to awareness and acceptance.

\subsection{Intersectional effects on awareness and acceptance}\label{sec:results_maihda}

The GLMs above include several statistically significant pairwise interactions, particularly gender $\times$ age for acceptance. This raises the question of whether some groups, such as older, foreign-born women with lower educational attainment, face larger gaps than the sum of those associated with each characteristic. We test this with MAIHDA across the 87 sociodemographic strata (4,884 respondents) using three nested models: an empty one, one adding the sociodemographic effects, and one further adding behavioural controls.

\begin{figure}[!htbp]
  \begin{center}
  \includegraphics[width=1\textwidth]{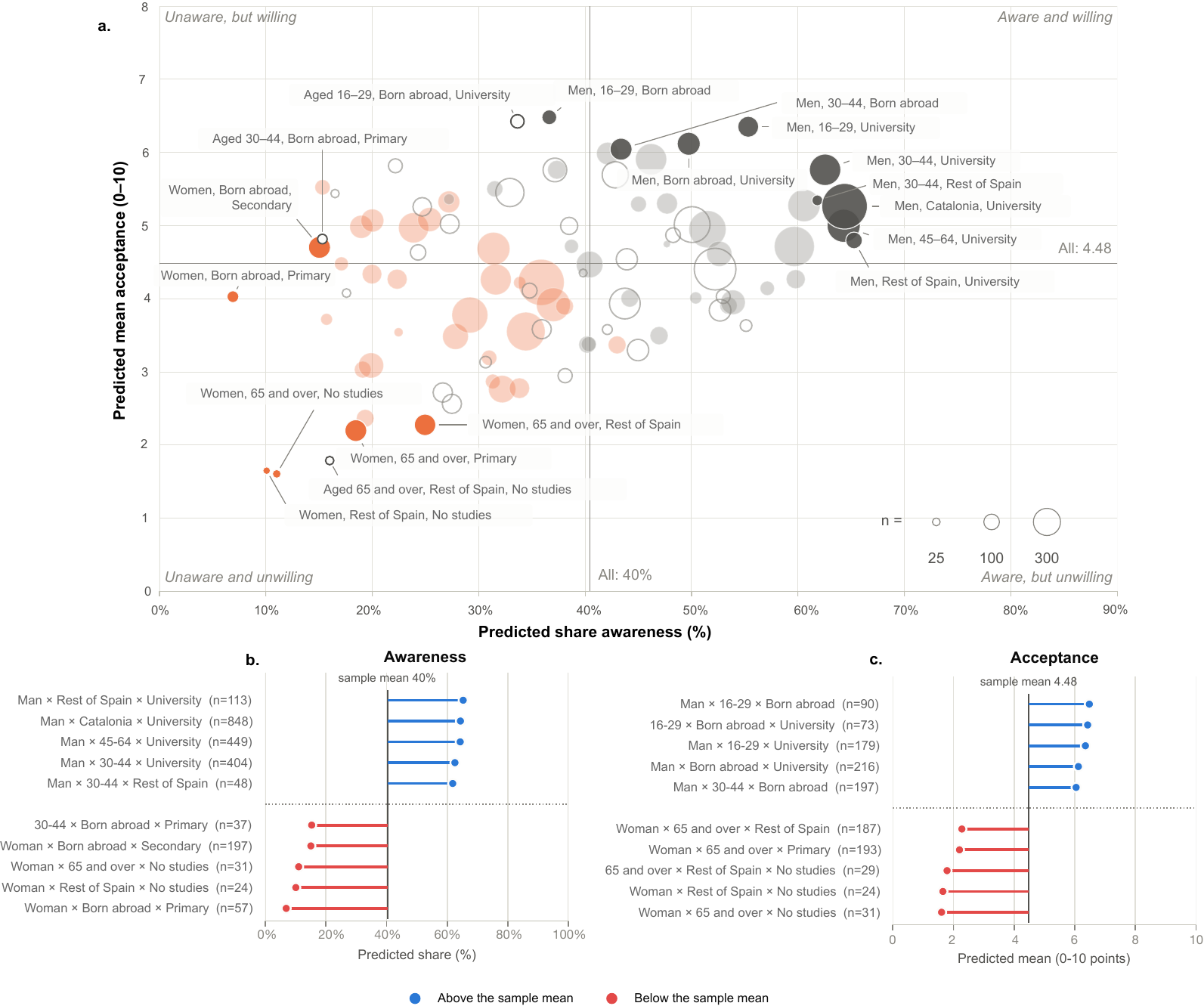}
  \end{center}
\caption{\textbf{Predicted awareness and acceptance by combinations of three sociodemographic characteristics.} 
\textbf{a.} Predicted awareness against predicted acceptance for each combination with at least 20 respondents. Bubble size is the number of respondents, colour represents combinations including women (orange) and men (grey), and outlined bubbles are combinations without gender. Predictions come from the MAIHDA main-effects model with behavioural controls, so they reflect additive effects only. Combinations with the highest and lowest predicted awareness (\textbf{b}) and acceptance (\textbf{c}), with the number of respondents in parentheses.}
\label{fig:maihda_triads}
\end{figure}

Even in the additive model of sociodemographic characteristics with behavioural controls, predicted awareness and acceptance vary widely across combinations of three characteristics with at least 20 respondents. Fig.~\ref{fig:maihda_triads}\textbf{a} shows the sharp gender divide in awareness compared to acceptance. For example, women born abroad with secondary education show acceptance levels similar to those of men from the rest of Spain with university education. The combinations with the highest predicted awareness mostly involve men with a university degree, and those with the lowest mostly involve women with little or no formal education (Fig.~\ref{fig:maihda_triads}\textbf{b}). Predicted acceptance is highest for young men and lowest for older women with low educational attainment (Fig.~\ref{fig:maihda_triads}\textbf{c}). The question is therefore whether these stacked disadvantages exceed the sum of their parts.

We find the opposite of a sharply synergistic pattern. Strata account for 11.1--12.4\% of the variance in awareness and acceptance. Adding each sociodemographic variable's own effect explains 90--99\% of that variance. Once behavioural controls are included, interactions between characteristics account for at most 1.1\% of the total variance. In practical terms, someone who is simultaneously a woman, older, and with lower levels of formal education faces a gap close to the sum of the three individual gaps. We have not identified any combination of characteristics with a severe penalty beyond what each characteristic contributes on its own.  The expected benefit results are provided in Appendix \ref{appendixB}.

Since gaps are mainly additive, policies aimed at single groups, such as outreach to women or older residents, are a reasonable starting point for reducing mobility inequalities, without tailoring interventions to every combination of characteristics. However, such approaches should not preclude more targeted or intersectionality informed measures where persistent barriers warrant them. Rather, they offer a potentially simpler and more scalable starting point for a city's mobility-equity programme, while allowing resources to be directed towards groups facing the greatest barriers as evidence accumulates. The gaps shown in Fig.~\ref{fig:maihda_triads} remain highly relevant for policy, even if the contribution of intersecting characteristics is predominantly additive rather than synergistic: limited evidence of synergistic effects does not imply that inequalities are unimportant, that individual characteristics fully capture people's experiences, or that intersectional perspectives are unnecessary for designing inclusive mobility policies.

\section{Discussion}\label{sec:discussion}

This study offers an analytical and intersectional perspective on awareness, acceptance, and expected benefits of autonomous vehicles in the Barcelona province by integrating sociodemographic characteristics, mobility patterns, and familiarity with digital tools. The results show that awareness of autonomous services in the region remains limited, with around 60\% of respondents unfamiliar with their existence. Moreover, awareness is only weakly correlated with acceptance and expected benefits ($r \leq 0.14$), which suggests that access to information alone does not foster acceptance. This finding contrasts with previous studies \cite{jing2020determinants}, which identify awareness as a necessary precursor to adoption. Instead, it supports previous work challenging the idea that providing more information necessarily leads to greater acceptance \cite{stilgoe2021rejecting}. Other studies have similarly found that prior knowledge of AVs is only weakly or even negatively associated with willingness to use them \cite{kaye2021stated}. However, this pattern is not universal, as observed in non-Western contexts \cite{tan2024knowledge}.

Awareness and acceptance are also decoupled in their correlates, as they are associated with partly distinct sets of factors. Gender and education are associated with both awareness and acceptance. Women report lower awareness and acceptance than men, and also expect fewer benefits. This may relate to the mobility of care, as women often make more complex trips, with more than one mode and frequent accompaniment of dependent people \cite{ravensbergen2023exploratory}. Whether autonomous vehicle design can respond to these needs remains an open question. Respondents with higher educational attainment are more aware of AVs and more willing to use them, consistent with the profile of AV enthusiasts reported in previous research \cite{aldakkhelallah2023public}. Age, in contrast, is mainly associated with acceptance and expected benefits, which decline steadily with age, whereas awareness is non-linearly related to it. Most previous studies examine gender differences in acceptance-related outcomes, such as trust, comfort and perceived safety, rather than in awareness. Moreover, gender differences in acceptance are not consistent across countries \cite{torrao2025understanding}. The only directly comparable study we identified that modelled awareness as a distinct outcome similarly found men reporting higher awareness than women across all age groups \cite{havlivckova2019role}, which offers a partial precedent for the gender-awareness pattern we report. While gender is often linked to AV acceptance, its role in AV awareness remains less studied. We also find that acceptance decreases more sharply with age among women. These disparities suggest that deploying autonomous mobility systems may reinforce existing mobility inequalities. 

Behavioural factors also play a significant role, particularly regarding acceptance. Public transport users tend to show higher levels of acceptance, especially among younger respondents, supporting earlier findings \cite{nguyen2025acceptance}. This pattern is consistent with the idea that positive experiences with existing mobility systems are associated with greater openness to innovation. The higher acceptance among public transport users suggests that early adoption may be concentrated among residents who already use public transport. In particular, our work shows that the expected benefits of these mobility solutions are associated with the adoption of digital tools.

Acceptance also varies by service type. Expected use of autonomous services is higher for rail-based systems than for road-based ones, suggesting that operational environments with fewer traffic interactions may be perceived as safer. This result is consistent with previous research highlighting the importance of trust and perceived risk in the adoption of autonomous mobility \cite{liu2019public}.

\subsection{Limitations}\label{sec:limitations}

Several limitations should be considered when interpreting these results. Full details and additional robustness checks are reported in the Appendix. First, the explanatory power of the models is modest and does not provide a complete account of the factors shaping perceptions of autonomous vehicles. Variables such as trust, perceived risk, and other attitudinal dimensions, which were not collected in the survey, are likely to play an important role. Second, the data are cross-sectional and self-reported, which limits causal inference, while awareness is measured through a single binary question that cannot capture different levels of knowledge about the technology. Third, the CART analyses were estimated on the full analytic sample using a fixed pruning parameter and without a separate test set. The resulting trees should therefore be interpreted as descriptive tools for identifying patterns within the sample rather than as predictive models.

\section{Policy implications}\label{sec:policy}

The benefits often attributed to autonomous mobility, such as improved efficiency, reduced congestion and enhanced safety \cite{neufville2022potential} depend on behavioural responses and modal shifts \cite{maciejewski2018congestion, cohen2019automated}. Our results show that frequent drivers, whose shift away from private cars would deliver the largest gains, are more aware of AVs but no more willing to use them. Unless incentives and service design specifically target this group, autonomous mobility could reinforce rather than reduce car dependence.

Because sociodemographic gaps are mainly additive, cities do not need a separate strategy for every combination of characteristics. Groups with lower awareness and acceptance, namely women, older residents and those with lower educational attainment, can be reached through single-group outreach and involved early through co-design and targeted trials, rather than treated as late adopters. Since awareness is only weakly related to acceptance, these efforts should rely on direct experience, such as demonstration rides, rather than on information campaigns.

The higher acceptance of rail-based services also points to a phased deployment. Driverless metro lines already operate in Barcelona, and the trust built there could be extended gradually to road-based services, starting with segregated lanes, then geographically bounded services, and finally wider integration into mixed traffic.

\section{Conclusion}\label{sec:conclusion}

Awareness, acceptance and expected benefits of autonomous vehicles in the Barcelona region are associated with partly distinct factors. Awareness depends mainly on gender, education and car use, whereas acceptance declines with age, especially among women, and is highest among younger, digitally engaged public transport users. These gaps are largely additive rather than synergistic, but they are large enough to matter for policy. Because awareness is only weakly related to acceptance, and frequent drivers are no more willing to use AVs, information alone will not close them. Without targeted action, autonomous mobility in Barcelona is likely to reach first the residents already best served by the transport system, rather than those whose shift would bring the greatest social and environmental gains.

\subsection*{Data and code availability}

This study uses microdata from the 2024 Weekday Mobility Survey (Enquesta de Mobilitat en Dia Feiner, EMEF), 
conducted by the Metropolitan Transport Authority of Barcelona (ATM) and the Observatori de la Mobilitat a 
Catalunya (OMC). Microdata are publicly available from the OMC \cite{EMEF}. 


\subsection*{CRediT authorship contribution statement}

{\bf A. Bassolas:} Conceptualization, Methodology, Software, Validation, Formal analysis, Investigation, Data Curation, Writing - Original Draft, Writing - Review \& Editing, Visualization. 
{\bf J. Martín-Oriol:} Validation, Data Curation, Writing - Review \& Editing. 
{\bf J. Vicens:} Conceptualization, Methodology, Software, Validation, Formal analysis, Investigation, Data Curation, Writing - Original Draft, Writing - Review \& Editing, Visualization.

\subsection*{Acknowledgements}

This research has received funding from the European Union's Horizon Europe research and innovation  programme under grant agreement No.~101147484 (Diversify-CCAM). A.B and J.V also acknowledge the support of the  Agència de Gestió d'Ajuts Universitaris i de Recerca (AGAUR), Generalitat de Catalunya, through the research group CODES (2025 SGR 00032).

\subsection*{Declaration of Generative AI and AI-assisted technologies}

During the preparation of this work, the authors used Claude (Anthropic) to improve the language, grammar and clarity of the manuscript, and to support parts of the data analysis under the authors' supervision. The research questions, methodological decisions, interpretation of results and conclusions are the authors' own, and all analyses were designed, checked and validated by the authors. After using this tool, the authors reviewed and edited the content as needed and take full responsibility for the content of the publication.

\bibliography{arxiv/bibliography}

\clearpage

\appendix

 \setcounter{section}{0} \renewcommand{\thesection}{S\arabic{section}} \setcounter{figure}{0} \renewcommand{\thefigure}{S\arabic{figure}} \setcounter{table}{0} \renewcommand{\thetable}{S\arabic{table}}

\begin{center} {
\LARGE\bfseries Supplementary Material}\\[0.5cm] 
{\large Awareness and willingness to use autonomous vehicles: Sociodemographic and behavioural inequalities in the Barcelona metropolitan region} 

\end{center}

This document is the Supplementary material referenced in the main text. It provides the survey questions, variable definitions, additional descriptive results, robustness checks and full model outputs supporting the Results section.

\section{Data, variable definitions, and analytical specification}\label{appendixA}

\subsection{The EMEF survey}\label{appendix_data}

Table~\ref{tab:representativeness} compares the survey sample with the population of SIMMB residents aged 16 and over, using EMEF estimates based on census-calibrated weights \cite{SM_EMEF}. Differences are in percentage points. The sample stays within about three points of the population on gender, age, education and area of residence. The largest gap is in place of birth: residents born abroad are under-represented by about eight points, and residents born in Catalonia are over-represented by about the same amount. Respondents also drive slightly more often, and use public transport slightly less often, than the population as a whole.

\begin{table}[htbp]
\centering
\caption{Profile of the study samples compared with the weighted population of SIMMB residents aged 16 and over (2024).}
\label{tab:representativeness}
\begin{tabular}{lrrrr}
\toprule
 & \multicolumn{3}{c}{Sample (\%)} & Population (\%) \\
\cmidrule(lr){2-4}
 & Total & Awareness \& & Expected & weighted \\
 & & acceptance & benefits & \\
 & $n = 5{,}757$ & $n = 4{,}884$ & $n = 4{,}594$ & \\
\midrule
\textit{Gender} & & & & \\
\quad Women & 51.3 & 51.2 & 50.5 & 51.6 \\[3pt]
\textit{Age} & & & & \\
\quad 16--29 & 17.7 & 19.8 & 20.7 & 18.7 \\
\quad 30--44 & 25.5 & 27.0 & 27.5 & 23.9 \\
\quad 45--64 & 34.2 & 34.4 & 34.7 & 34.4 \\
\quad 65 and over & 22.6 & 18.7 & 17.0 & 22.9 \\[3pt]
\textit{Place of birth} & & & & \\
\quad Catalonia & 68.6 & 68.7 & 69.1 & 60.4 \\
\quad Rest of Spain & 14.0 & 12.9 & 12.5 & 14.0 \\
\quad Abroad & 17.3 & 18.4 & 18.4 & 25.6 \\[3pt]
\textit{Education} & & & & \\
\quad University degree & 47.5 & 49.0 & 49.4 & 44.6 \\[3pt]
\textit{Area of residence} & & & & \\
\quad Barcelona & 30.9 & 32.3 & 31.8 & 29.5 \\
\quad Rest of the AMB & 25.9 & 26.2 & 26.6 & 28.9 \\
\quad Rest of the SIMMB & 43.2 & 41.5 & 41.6 & 41.7 \\[3pt]
\textit{Mode use (at least several times a week)} & & & & \\
\quad Drives a car & 47.0 & 46.8 & 47.6 & 42.5 \\
\quad Uses public transport & 37.9 & 40.6 & 40.7 & 41.2 \\
\bottomrule
\end{tabular}

\vspace{4pt}
\begin{minipage}{0.95\linewidth}
\footnotesize
\textit{Note:} Total: Autumn respondents with valid sociodemographic and mode-use answers. Awareness \& acceptance: Sample used to analyse AV awareness and acceptance. Expected benefits: Sample used to analyse AV expected benefits. Population figures are 2024 EMEF estimates for residents aged 16 and over, computed from all 11{,}420 respondents of the original sample with census-calibrated weights \cite{EMEF}. Percentages may not sum to 100 because of rounding.
\end{minipage}
\end{table}

\subsection{Survey questions}\label{appendix1}

\begingroup
The survey questions on autonomous vehicles, translated into English, were formulated as follows.
\small
\setlist[enumerate]{nosep, leftmargin=*, label=(\arabic*)}
\setlength{\parindent}{0pt}

\medskip
\textbf{P32. Have you heard of or do you know what autonomous vehicles are?}

\begin{enumerate}
    \item Yes, I have heard of them.
    \item No, I have not heard of them / I am not familiar with the topic.
    \textit{[READ: An autonomous vehicle is a means of transport
    that moves without a driver (it can be a car, metro, bus, etc.).]}
    \item Other. Please specify:
    \item DK/NA.
\end{enumerate}

\medskip
\textbf{P33. On a scale from 0 to 10, how willing would you be
to use the following autonomous vehicles?}
\textit{(0 = ``Not at all'', 10 = ``Very willing'')}

\begin{enumerate*}[label=(\arabic*), itemjoin={{\quad}}]
    \item Car
    \item Taxi
    \item Bus
    \item Tram
    \item Metro
\end{enumerate*}

\medskip
\textbf{P34. On a scale from 0 to 10, how much do you agree
with the following statements about shared autonomous vehicles?}
\textit{(0 = ``Strongly disagree'', 10 = ``Strongly agree'')}

\begin{enumerate}
    \item Accidents would be reduced because it is safer to let
    the autonomous vehicle make decisions during the trip.
    \item They would be useful in rural areas or places with
    little public transport.
    \item They would improve access to transport for people
    with disabilities and the elderly.
    \item They would reduce dependence on private cars and
    encourage the use of shared vehicles.
\end{enumerate}

\endgroup

\begin{figure}[!htbp]
  \begin{center}
  \includegraphics[width=0.8\textwidth]{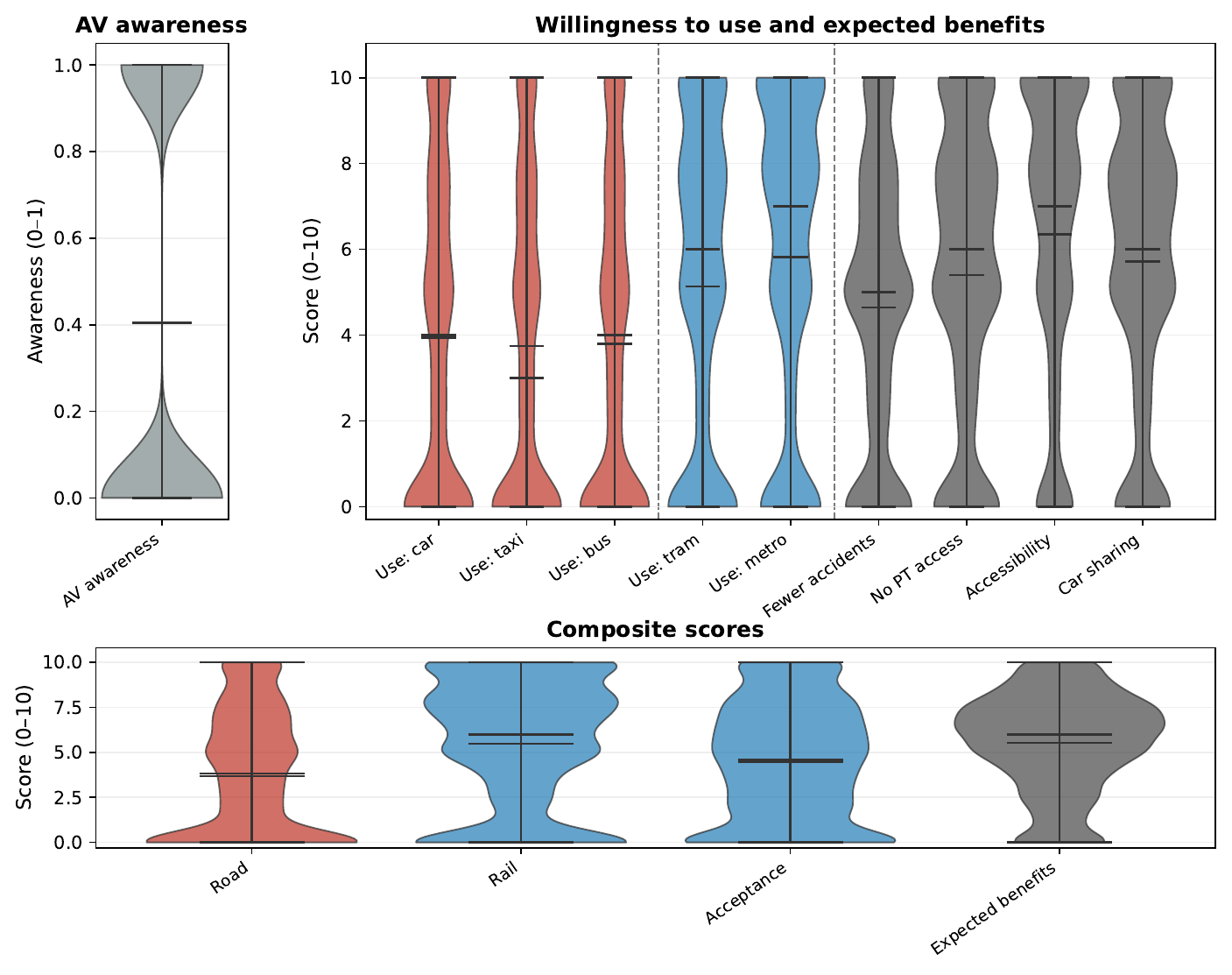}
  \end{center}
\caption{\textbf{Distribution of answers on AV awareness, willingness to use and expected benefits.} Violin plots of item scores (0--10) and composite scores. Horizontal lines mark the mean and median. }
  \label{fig:autonomous}
\end{figure}

The detailed distribution of answers for each question is reported in Fig.~\ref{fig:autonomous}.

\subsection{Variable definitions and score construction}\label{appendix_scores}

To examine the factors associated with perceptions of autonomous mobility, we organise the variables into three groups: sociodemographic characteristics, behavioural and mobility-related variables, and AV perception outcomes. This classification distinguishes structural individual attributes, mobility behaviour and technological engagement, and attitudinal responses. Sociodemographic and behavioural variables are treated as explanatory correlates, while perception outcomes capture awareness, willingness to use, and evaluations of autonomous services.

Sociodemographic variables capture the characteristics of respondents and are the following:

 \begin{itemize}
        \item \emph{Gender (S01)}: categorical variable indicating the respondent's gender (woman or man).

        \item \emph{Age (S02)}: categorical variable indicating the respondent's age group (16--29, 30--44, 45--64, and 65 or older).

        \item \emph{Education level (S04)}: categorical variable indicating the highest level of education attained (no formal education, primary education, secondary education, and higher (tertiary) education).

        \item \emph{Place of birth (S03)}: categorical variable indicating the respondent's place of birth (Catalonia, rest of Spain, and other countries).

        \item \emph{Place of residence (CAMB)}: categorical variable indicating the area of residence within the study region (municipality of Barcelona, rest of the metropolitan area, and rest of the SIMMB). For details see Fig. 1 of the main paper.
    \end{itemize}

Behavioural and mobility-related variables capture patterns of transport use, evaluations of the transport system, and engagement with digital technologies. In particular, we focus on the modal choice of respondents, their perceived quality of public transport infrastructure and the use of digital technologies. 

    \begin{itemize}
\item \emph{Transportation mode usage}: ordinal variable measuring the frequency of use of different transportation modes based on self-reported habitual usage, ranging from 0 (never) to 7 (daily or almost daily). The two variables selected are car usage as a driver (V08\_4) and public transport use (V08\_8), which capture complementary mobility behaviours across the metropolitan area. While other modes (e.g., metro) are also correlated with the dependent variables, they are excluded due to their limited spatial coverage across the metropolitan area, which could bias interpretation. The selected variables are retained in their original ordinal form (0--7 scale), preserving the reported frequency of use.

\item \emph{Public transport infrastructure evaluation}: the questions in this section report the level of satisfaction with public transport infrastructure at three levels. These questions capture on a scale from 0 to 10 the perceived availability of public transport services for travel within the municipality (V07A), the perceived availability of services for travel to other municipalities in the region (V07B), the perceived overall quality of the public transport network within the municipality (V07C). Based on these questions, we construct a synthetic indicator (PT rating), which is calculated as the average over the three questions. For the CART analysis only, we discretise this indicator into quintiles (Q1--Q5), while the GLMs use the original 0--10 score.

\item \emph{App adoption and tech openness}: these two variables come from questions on a mobility application integrating public transport and bike-sharing information.
    \begin{itemize}
        \item \emph{App adoption} combines two yes/no questions: whether the application would change the respondent's mobility habits (V30), and whether the respondent would use it if implemented (V31B). It has three levels: low (no to both), mid (yes to one) and high (yes to both).
        \item \emph{Tech openness} is proxied by the respondent's evaluation of the application's implementation (V31A), from 0 (very negative) to 10 (very positive). The GLMs use the original score, while the CART analysis discretises it into quintiles.
    \end{itemize}
    \end{itemize}

The last group of questions focuses on perceptions of autonomous services and provides the dependent variables of this study:

    \begin{itemize}

        \item \emph{Awareness of autonomous vehicles}: binary variable (No/Yes) capturing whether the respondent is familiar with autonomous vehicles (V32\_W2).

        \item \emph{Acceptance of autonomous vehicles}:

        \begin{itemize}
            \item \emph{Overall acceptance}: average acceptance all modes including car (V33\_1\_W2), taxi (V33\_2\_W2), bus (V33\_3\_W2), tram (V33\_4\_W2), and metro (V33\_5\_W2).
            \item \emph{Road-based services}: average acceptance of autonomous car (V33\_1\_W2), taxi (V33\_2\_W2) and bus (V33\_3\_W2).
            \item \emph{Rail-based services}: average acceptance of autonomous tramway (V33\_4\_W2), and metro (V33\_5\_W2).
        \end{itemize}

        \item \emph{Expected benefits of autonomous vehicles}: index constructed from agreement with statements regarding safety (V34\_1\_W2), usefulness in low-service areas (V34\_2\_W2), useful for older adults and people with disabilities (V34\_3\_W2), and reduction of private car dependence (V34\_4\_W2). These items capture distinct dimensions of perceived impacts and are combined to provide a general measure of perceived benefits.
    \end{itemize}

\begin{table}[!htbp]
\centering
\caption{\textbf{Summary of variables used in the analysis, including question codes, dimensions, and statistical types after transformation.}}
\begin{tabular}{p{3.5cm} p{3.5cm} p{3cm} p{4.5cm}}
\hline
\textbf{Variable Name} & \textbf{Question Code(s)} & \textbf{Dimension} & \textbf{Type} \\
\hline

Gender & S01 & Sociodemographic & Binary (Woman, Man) \\

Age & S02 & Sociodemographic & Ordinal (16--29, 30--44, 45--64, 65+) \\

Education Level & S04 & Sociodemographic & Ordinal (No formal, Primary, Secondary, Higher) \\

Birth Place & S03 & Sociodemographic & Nominal (Catalonia, Rest of Spain, Other countries) \\

Residence & CAMB & Sociodemographic & Nominal (BCN, Rest of AMB, Rest of SIMMB) \\

Car Usage & V08\_4 & Behavioural & Ordinal (Likert scale 0--7) \\

PT Usage & V08\_8 & Behavioural & Ordinal (Likert scale 0--7) \\

PT Rating & V07A, V07B, V07C & Behavioural & Continuous (0--10). Quintiles in CART \\

App Adoption & V30, V31B & Behavioural & Nominal (Low/Mid/High) \\

Tech openness & V31A & Behavioural & Continuous (0--10). Quintiles in CART \\

AV Awareness & V32\_W2 & AV perception & Binary (0/1) \\

AV Acceptance & V33\_1\_W2--V33\_5\_W2 & AV perception & Continuous (0--10 scale) \\

Road AV Acceptance & V33\_1\_W2--V33\_3\_W2 & AV perception & Continuous (0--10 scale) \\

Rail AV Acceptance & V33\_4\_W2--V33\_5\_W2 & AV perception & Continuous (0--10 scale) \\

AV Expected Benefits & V34\_1\_W2--V34\_4\_W2 & AV perception & Continuous (0--10 scale) \\

\hline
\end{tabular}
\label{tab:variables}

\vspace{0.3cm}
\footnotesize{AV = Autonomous Vehicle, PT = Public Transport, BCN = municipality of Barcelona, AMB = Metropolitan Area of Barcelona, SIMMB = Integrated Metropolitan Mobility System of Barcelona.}
\end{table}

Although the survey items are measured using Likert-type scales, the original questions have at least eight levels, except for App adoption, which is treated as categorical and the sociodemographic characteristics of age and education. According to the methodological literature, ordinal scales with five or more levels can be treated as continuous without introducing significant bias \cite{SM_rhemtulla2012can, SM_li2016confirmatory}. Table~\ref {tab:variables} reports a detailed description of the variables used and the corresponding questions. After cleaning missing and unreported values for the selected questions, the final sample size analysed in this work is 4884 responses for the awareness and acceptance dimensions and 4594 for the expected benefits.

Table~\ref{tab:cronbach} reports Cronbach's $\alpha$ for the four composite scores used as outcomes: overall acceptance, road-based acceptance, rail-based acceptance and expected benefits. All values are above 0.8, which supports averaging the items of each composite into a single score.

\begin{table}[!htbp]
\centering
\caption{\textbf{Internal consistency of the composite scores.} Cronbach's $\alpha$ for the averaged willingness-to-use scores (overall, road-based and rail-based acceptance) and for the expected-benefits score. $n$ is the number of respondents with valid answers to all items in each composite and $k$ the number of items.}
\label{tab:cronbach}
\begin{tabular}{lrrr}
\toprule
Composite & $n$ & $k$ & Cronbach's $\alpha$ \\
\midrule
AV acceptance & 4884 & 5 & 0.935 \\
Road AV acceptance & 4884 & 3 & 0.947 \\
Rail AV acceptance & 4884 & 2 & 0.921 \\
AV expected benefits & 4594 & 4 & 0.836 \\
\bottomrule
\end{tabular}

\end{table}

\begin{figure}[!htbp]
  \begin{center}
  \includegraphics[width=\textwidth]{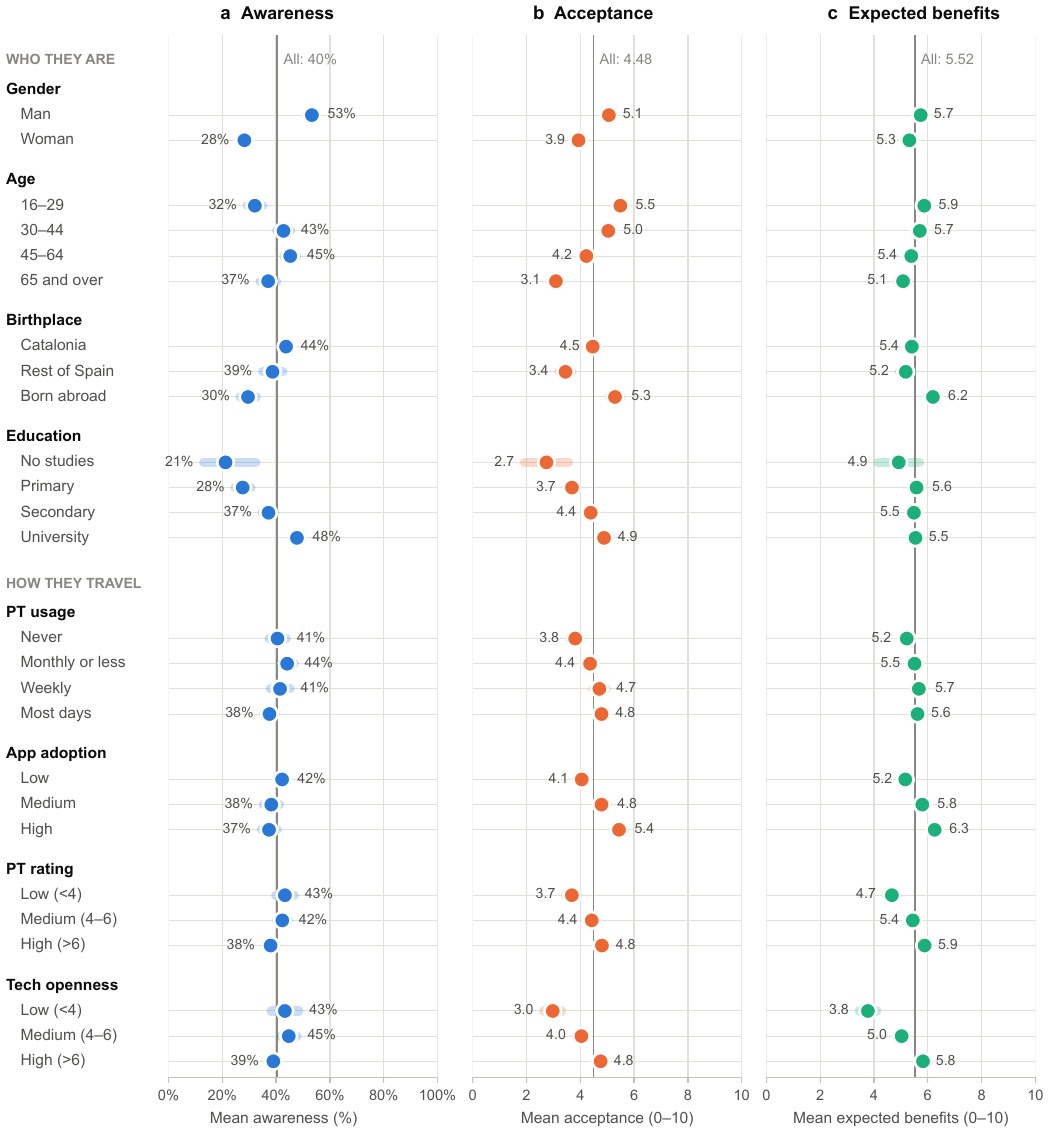}
  \end{center}
\caption{\textbf{Awareness, acceptance and expected benefits by sociodemographic and behavioural group.} \textbf{a} Share of respondents who have heard of autonomous vehicles. \textbf{b} Mean willingness to use autonomous vehicles (0--10 scale). \textbf{c} Expected benefits from AV mobility services (0--10 scale). Groups are defined by gender, age, birthplace and education and by public transport usage, app adoption, public transport rating and tech openness.}
\label{fig:sociodemographics_autonomous}
\end{figure}

Fig.~\ref{fig:sociodemographics_autonomous} shows awareness and mean willingness to use autonomous vehicles by sociodemographic and behavioural group.

\begin{figure}[!htbp]
  \begin{center}
  \includegraphics[width=0.7\textwidth]{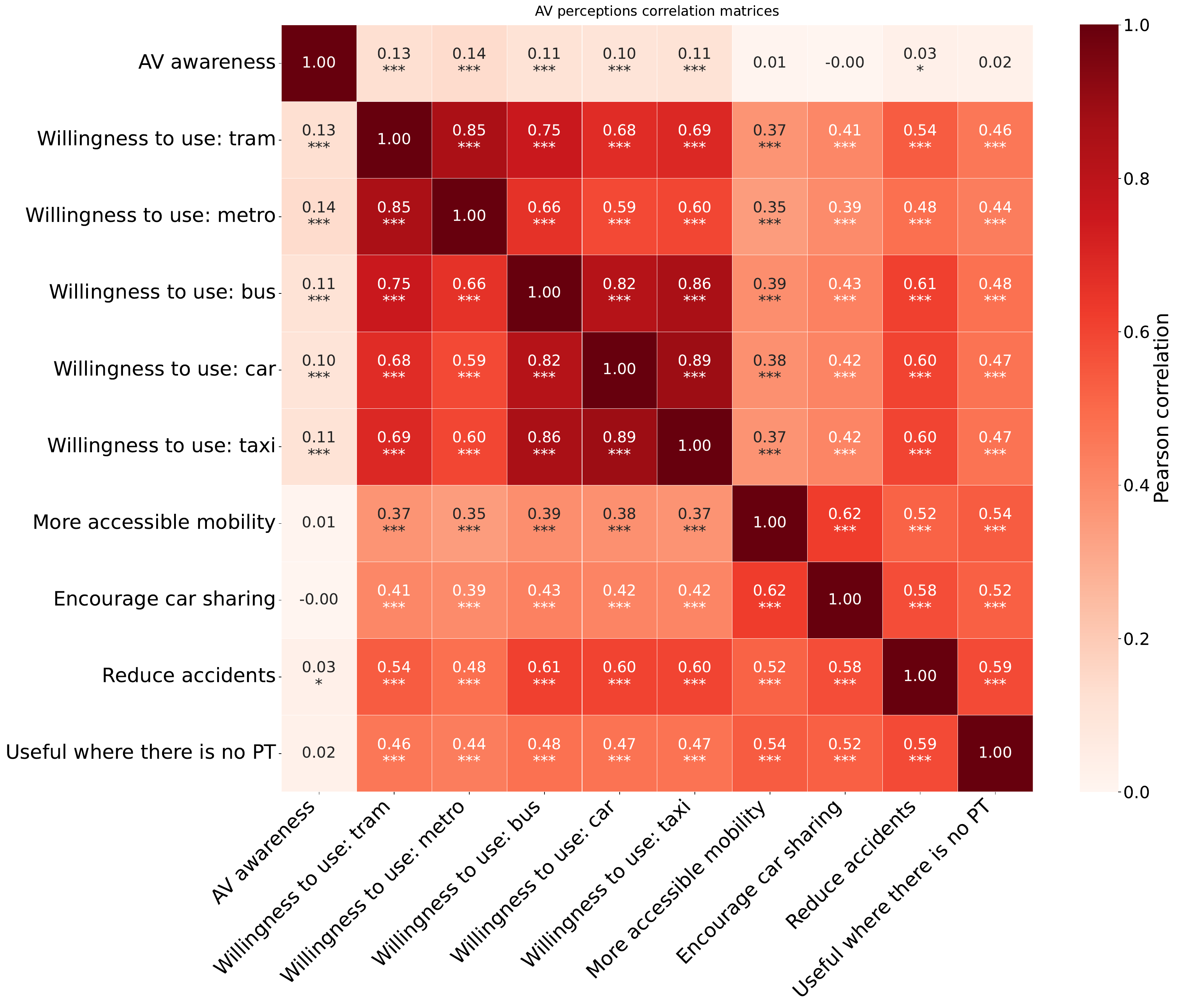}
  \end{center}
\caption{\textbf{Correlations between AV awareness, willingness to use AV services and expected benefits.} Pearson correlation coefficients between awareness, willingness to use AV-based services (tram, metro, bus, car, taxi) and agreement with the four expected-benefit statements.}
  \label{fig:av_items_correlation}
\end{figure}

Fig.~\ref{fig:autonomous} shows the full distribution of answers to each autonomous vehicle question. Fig.~\ref{fig:av_items_correlation} shows the item-level correlations between awareness, willingness to use each AV-based service, and the expected-benefit statements. The five willingness items are strongly correlated with each other ($r = 0.59$ to $0.89$), as are the four expected-benefit items ($r = 0.52$ to $0.62$), which supports averaging each set into a single score. Willingness and expected-benefit items are moderately correlated ($r = 0.35$ to $0.61$). Awareness is weakly correlated with the willingness items ($r\leq0.14$) and essentially uncorrelated with the expected-benefit items ($r = 0.00$ to $0.04$).

\subsection{Significance tests and correlation analysis}

\begin{figure}[!htbp]
  \begin{center}
  \includegraphics[width=\textwidth]{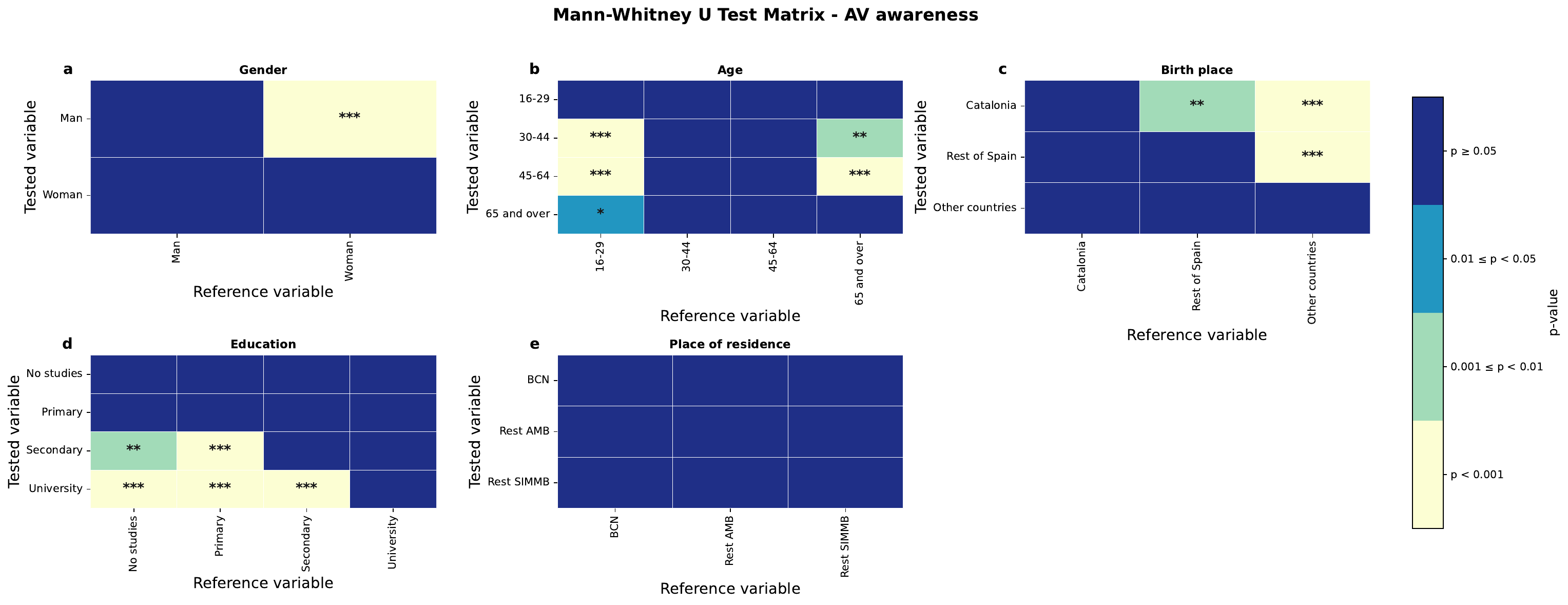}
  \end{center}
\caption{\textbf{Mann-Whitney U statistical tests for AV awareness.} Each cell shows a one-sided test of whether the row (tested) group scores higher than the column (reference) group. (\textbf{a}) gender, (\textbf{b}) age, (\textbf{c}) place of birth, (\textbf{d}) educational attainment, and (\textbf{e}) place of residence.}
  \label{fig:test_v32}
\end{figure}

\begin{figure}[!htbp]
  \begin{center}
  \includegraphics[width=\textwidth]{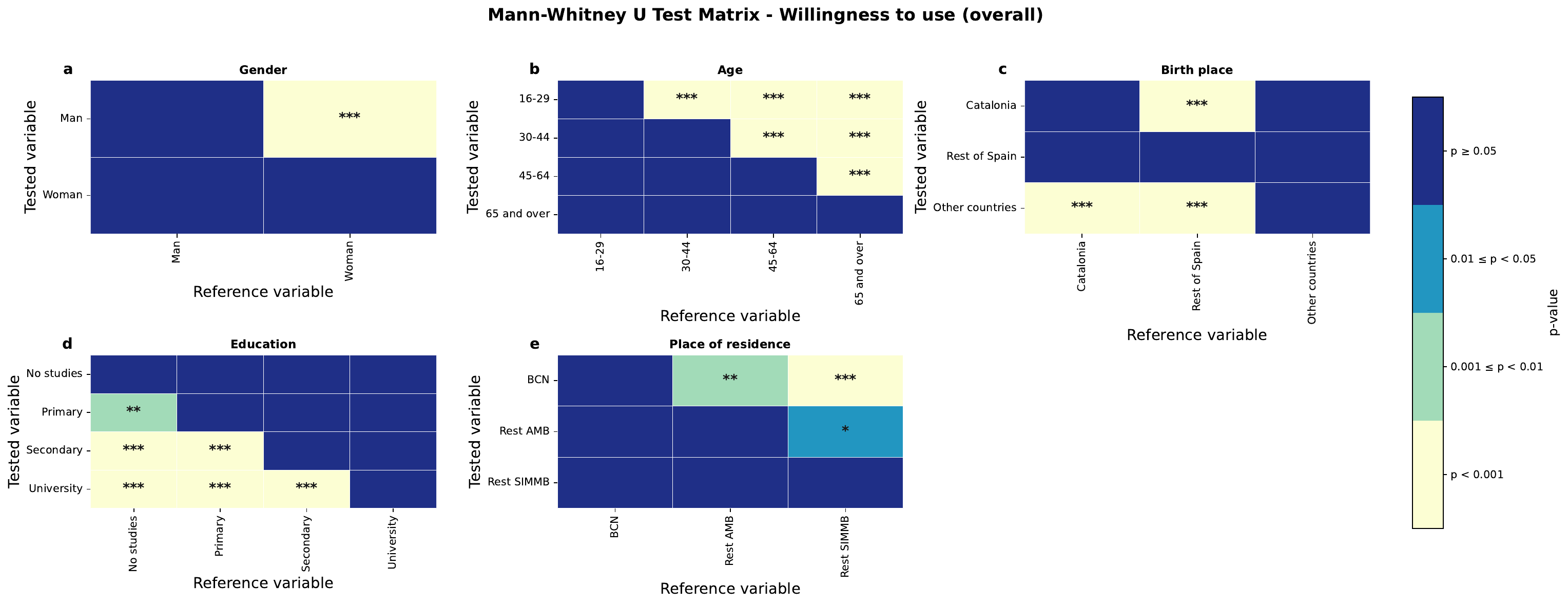}
  \end{center}
\caption{\textbf{Mann-Whitney U statistical tests for the willingness to use AV.} Each cell shows a one-sided test of whether the row (tested) group scores higher than the column (reference) group. (\textbf{a}) gender, (\textbf{b}) age, (\textbf{c}) place of birth, (\textbf{d}) educational attainment, and (\textbf{e}) place of residence.}
  \label{fig:test_v33}
\end{figure}

\begin{figure}[!htbp]
  \begin{center}
  \includegraphics[width=\textwidth]{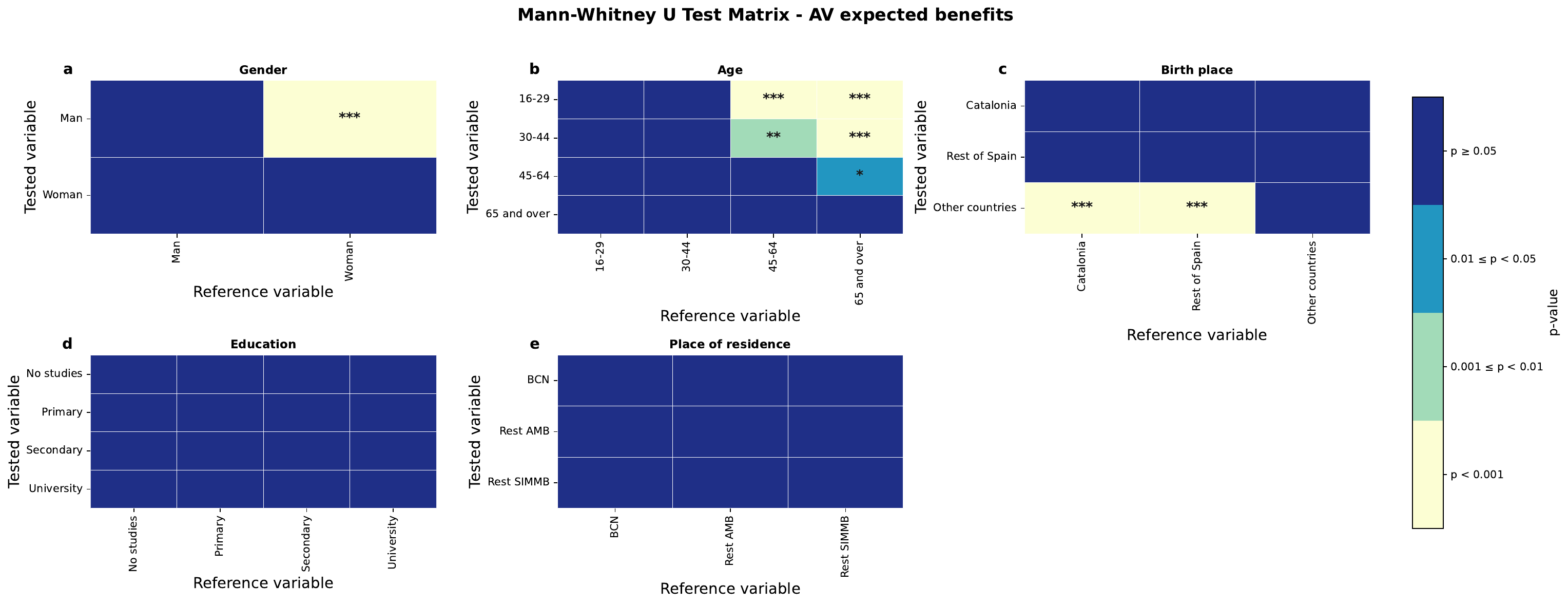}
  \end{center}
\caption{\textbf{Mann-Whitney U statistical tests for the AV expected benefits.}  Each cell shows a one-sided test of whether the row (tested) group scores higher than the column (reference) group. (\textbf{a}) gender, (\textbf{b}) age, (\textbf{c}) place of birth, (\textbf{d}) educational attainment, and (\textbf{e}) place of residence.}
  \label{fig:test_v34}
\end{figure}

Figures~\ref{fig:test_v32}--\ref{fig:test_v34} summarise the Mann--Whitney U tests comparing autonomous vehicle awareness, willingness to use, and perceived benefits across sociodemographic groups. The figures identify statistically significant differences between categories of gender, age, place of birth, education level, and place of residence.

\clearpage
\suppressfloats[t]

\section{Detailed results of the intersectional analysis}\label{appendixB}

\subsection{CART stability: bootstrap robustness check}\label{sec:cart_stability}

CART is a greedy, high-variance estimator, so we assessed how stable the reported profile trees are to resampling. For each outcome, we drew $1{,}000$ bootstrap samples (with replacement, of the same size as the analytic sample) and refitted the tree on each, using the same predictors and the hyperparameters as the reported trees. We evaluated stability at two levels. First, the root match rate is the share of bootstrap trees whose root split uses the same predictor as the reported tree (Table~\ref{tab:cart_root_split_stability}). We also evaluated partition agreement by comparing the leaf assignment of each refitted tree with that of the reported tree, using the adjusted Rand index (ARI) and normalised mutual information (NMI)  (Table~\ref{tab:cart_partition_bootstrap_agreement}). 

\begin{table}[!htbp]
\centering
\caption{CART root-split bootstrap stability (1000 resamples with replacement). Root match is the share of bootstrap trees whose first split uses the same variable as the full-sample tree.}
\label{tab:cart_root_split_stability}
\begin{tabular}{lp{3.1cm}rr}
\toprule
Outcome & Root split & $N$ & Root match\\
\midrule
AV awareness & Gender & 4884 & 99.3\% \\
AV acceptance & Age & 4884 & 99.3\% \\
AV expected benefits & Tech openness & 4594 & 85.7\% \\
Road AV acceptance & Age & 4884 & 98.7\% \\
Rail AV acceptance & Age & 4884 & 98.9\% \\
\bottomrule
\end{tabular}
\end{table}

\begin{table}[!htbp]
\centering
\caption{CART leaf-partition bootstrap agreement (1000 resamples with replacement). Each resampled tree is applied to the full analytic sample, and respondents are assigned to terminal leaves and compared to the partition from the tree fit on the full sample. We report the adjusted Rand index (ARI) and normalised mutual information (NMI).}
\label{tab:cart_partition_bootstrap_agreement}
\begin{tabular}{lrrrr}
\toprule
Outcome & $N$ & Leaves & ARI (mean $\pm$ SD) & NMI (mean $\pm$ SD) \\
\midrule
AV awareness & 4884 & 5 & 0.829 $\pm$ 0.117 & 0.876 $\pm$ 0.080 \\
AV acceptance & 4884 & 7 & 0.596 $\pm$ 0.185 & 0.725 $\pm$ 0.135 \\
AV expected benefits & 4594 & 7 & 0.464 $\pm$ 0.176 & 0.569 $\pm$ 0.162 \\
Road AV acceptance & 4884 & 7 & 0.598 $\pm$ 0.179 & 0.729 $\pm$ 0.126 \\
Rail AV acceptance & 4884 & 7 & 0.520 $\pm$ 0.234 & 0.634 $\pm$ 0.185 \\
\bottomrule
\end{tabular}
\end{table}

\subsection{CART segmentation for road and rail service acceptance}

\begin{figure}[!htbp]
  \begin{center}
  \includegraphics[width=\textwidth]{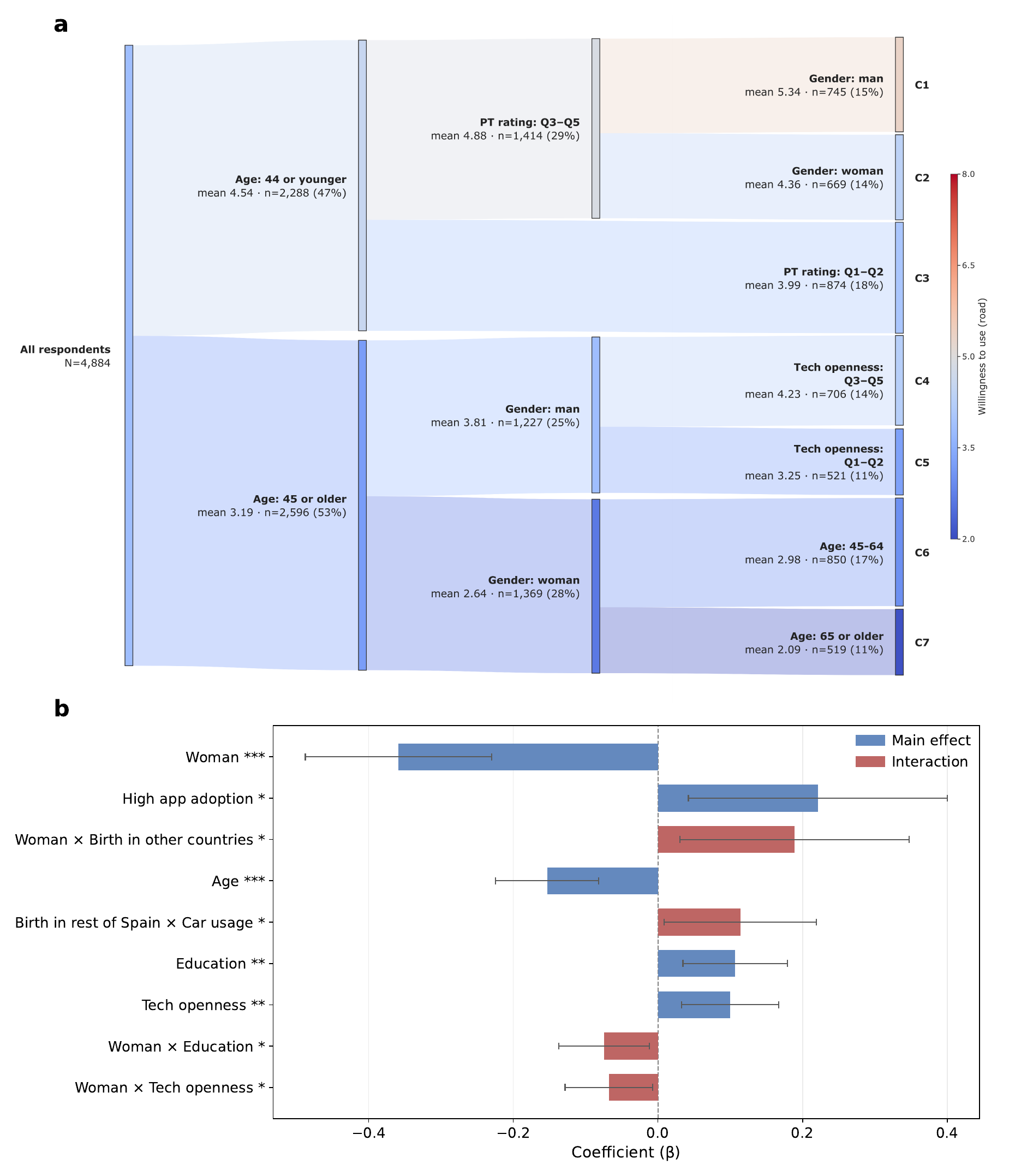}
  \end{center}
\caption{\textbf{CART and GLM analysis of the acceptance of road-based autonomous mobility services.}\textbf{a} Regression tree splitting the sample into seven clusters (C1--C7) based on sociodemographic and behavioural variables. Link width is proportional to the number of respondents and colour to the mean acceptance of road-based services (car, taxi and bus). \textbf{b} Coefficients ($\beta$) of the sociodemographic and behavioural GLM, with confidence intervals, ordered by absolute magnitude. Blue bars are main effects and red bars are interactions. Only significant terms are shown (* $p<0.05$, ** $p<0.01$, *** $p<0.001$).}
  \label{fig:profiles_v33_road}
\end{figure}

In this section, we present the results of the intersectional analysis of willingness to use road and rail services. For road services, willingness is lower than for rail, but the main patterns are similar. The tree (Fig.~\ref{fig:profiles_v33_road}a) first splits by age: respondents aged 45 or older have a mean willingness of $3.19$, compared with $4.54$ for younger respondents. Among younger respondents, higher public transport ratings are associated with higher willingness ($4.88$ versus $3.99$), and within the higher-rating group, men score higher than women ($5.34$ versus $4.36$). The regression model (Fig.~\ref{fig:profiles_v33_road}b) agrees with the tree: women and older respondents show lower willingness to use road services, while high app adoption, tech openness and education are associated with higher willingness. The negative interactions of gender with education and with tech openness show that these two factors are associated with a smaller increase in willingness for women than for men.

\begin{figure}[!htbp]
  \begin{center}
  \includegraphics[width=\textwidth]{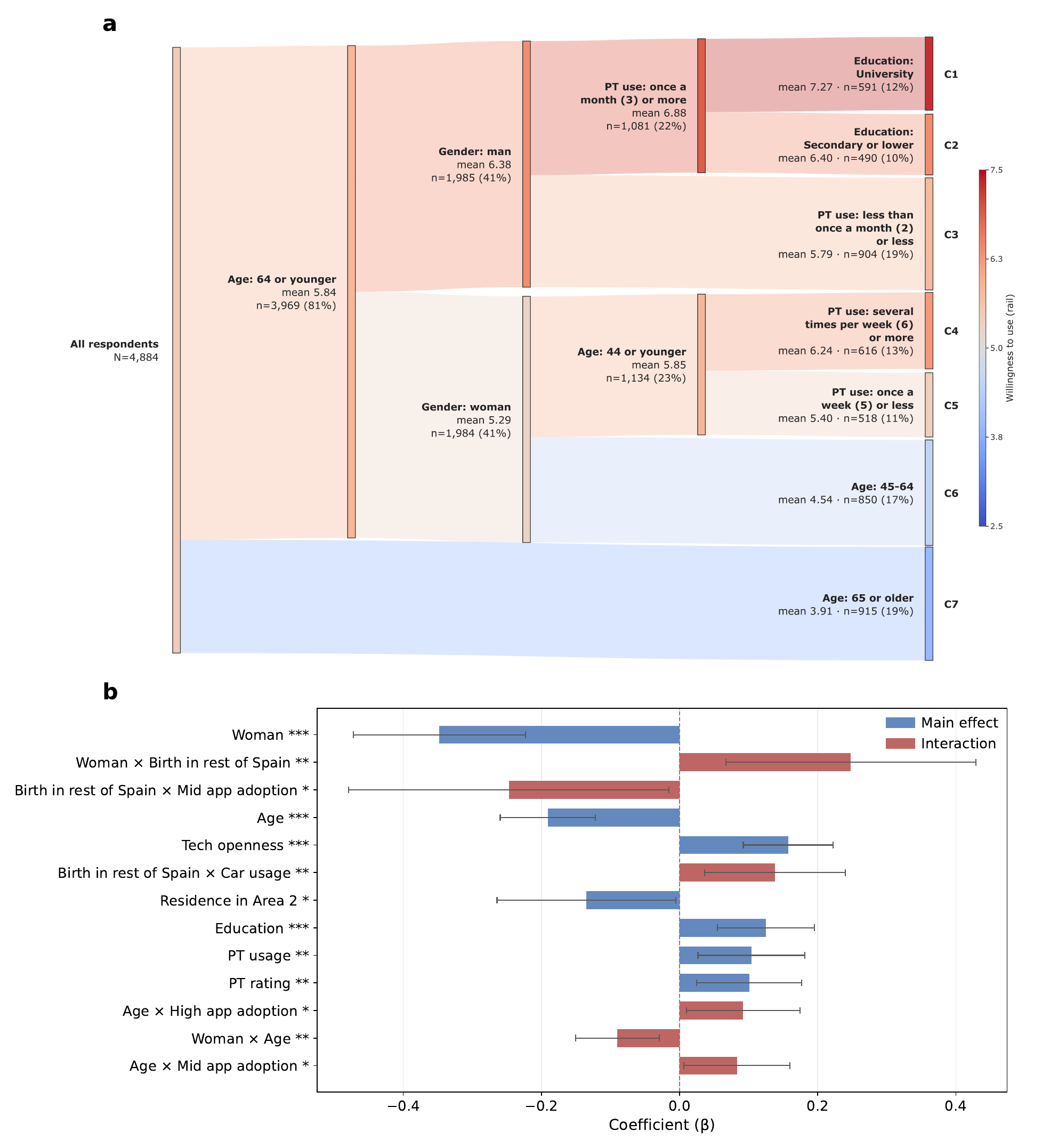}
  \end{center}
\caption{\textbf{CART and GLM analysis of the acceptance of rail-based autonomous mobility services.}\textbf{a} Regression tree splitting the sample into seven clusters (C1--C7) based on sociodemographic and behavioural variables. Link width is proportional to the number of respondents and colour to the mean acceptance of rail-based services (tram and metro). \textbf{b} Coefficients ($\beta$) of the sociodemographic and behavioural GLM, with confidence intervals, ordered by absolute magnitude. Blue bars are main effects and red bars are interactions. Only significant terms are shown (* $p<0.05$, ** $p<0.01$, *** $p<0.001$).}
  \label{fig:profiles_v33_rail}
\end{figure}

For rail services, willingness is higher than for road services, and the age pattern differs. The tree (Fig.~\ref{fig:profiles_v33_rail}a) first splits by age between respondents aged 65 or older with a mean willingness of $3.91$, and respondents younger than 65 with $5.84$. For rail, willingness drops only from age 65, whereas for road it drops from age 45. Among younger respondents, men score higher than women ($6.38$ versus $5.29$), a gap similar to that for road. Unlike for road, the tree is driven by public transport use, not by public transport ratings. Men who use public transport at least once a month score $6.88$, and those with a university degree score highest of all groups ($7.27$). Among women, willingness is lower for those aged 45--64 ($4.54$) than for those aged 44 or younger ($5.85$), and it is higher for those who use public transport more often. The regression model (Fig.~\ref{fig:profiles_v33_rail}b) shows the same main pattern as for road. Women and older respondents show lower willingness, while tech openness and education are associated with higher willingness. In contrast to road, public transport use and public transport rating are also positively associated with willingness for rail, and app adoption does not appear as a main effect. Interactions with place of birth appear in both models, and rail also shows interactions of age with gender and with app adoption.

\clearpage

\subsection{Expected benefits from AVs}\label{sec:results_benefits}

\begin{figure}[!htbp]
  \begin{center}
  \includegraphics[width=\textwidth]{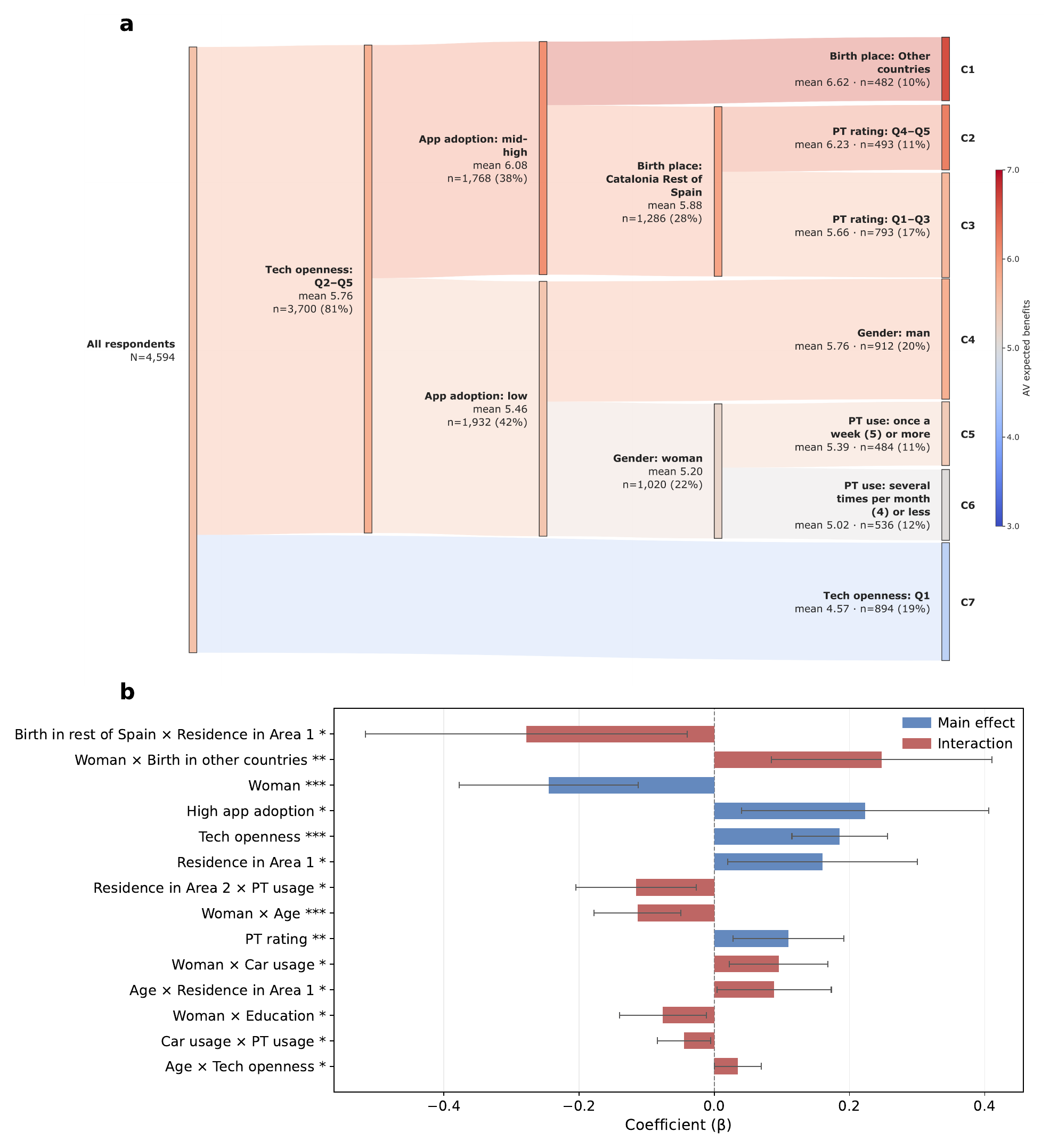}
  \end{center}
\caption{\textbf{CART and GLM analysis of the expected benefits of autonomous mobility services.}\textbf{a} Regression tree splitting the sample into seven clusters (C1--C7) based on sociodemographic and behavioural variables. Link width is proportional to the number of respondents and colour to the mean expected benefits. \textbf{b} Coefficients ($\beta$) of the sociodemographic and behavioural GLM, with confidence intervals, ordered by absolute magnitude. Blue bars are main effects and red bars are interactions. Only significant terms are shown (* $p<0.05$, ** $p<0.01$, *** $p<0.001$).}
  \label{fig:profiles_v34}
\end{figure}

Finally, we examine the profiles associated with expected benefits of autonomous mobility services (Fig.~\ref{fig:profiles_v34}). Unlike awareness and acceptance, the tree is mainly driven by behavioural variables, while sociodemographic variables appear only in later splits. Tech openness is the first split, with respondents in the lowest group (Q1) reporting lower expected benefits ($4.57$) than the others ($5.76$). Among respondents with higher tech openness, those with mid or high app adoption report higher benefits ($6.08$) than those with low adoption ($5.46$). Within the mid-to-high adoption group, respondents born outside Spain report the highest benefits ($6.62$). Among the remaining respondents, those with higher public transport ratings (Q4--Q5) also report higher benefits ($6.23$ versus $5.66$). In the low-adoption group, men report higher benefits than women ($5.76$ versus $5.20$). Among women, more frequent public transport users report higher benefits ($5.39$ versus $5.02$). However, this tree is the least stable of the five (Table S5), so the later splits should be interpreted with caution.

The regression model (Fig.~\ref{fig:profiles_v34}b) shows similar results. Tech openness, app adoption and public transport ratings are positively associated with expected benefits, while women report lower benefits than men. Among sociodemographic variables, only gender and residence in Area 1 show significant main effects. Several interactions involve gender. The gender gap increases with age and education, with older and more educated women reporting lower benefits relative to men with similar characteristics. However, the gap is smaller among respondents born outside Spain and those who use cars more frequently. Residence also interacts significantly with age, public transport use and place of birth.

Overall, behavioural factors are more strongly associated with expected benefits than sociodemographic characteristics. Respondents who are more open to technology, use more apps and rate public transport more positively tend to expect greater benefits from autonomous mobility. Although most sociodemographic variables have no significant main effects, gender remains important, particularly through its interactions with age, education, place of birth and car usage.

\clearpage

\subsection{Analysis of interaction effects in GLMs}

\begin{figure}[!htbp]
  \begin{center}
  \includegraphics[width=0.75\textwidth]{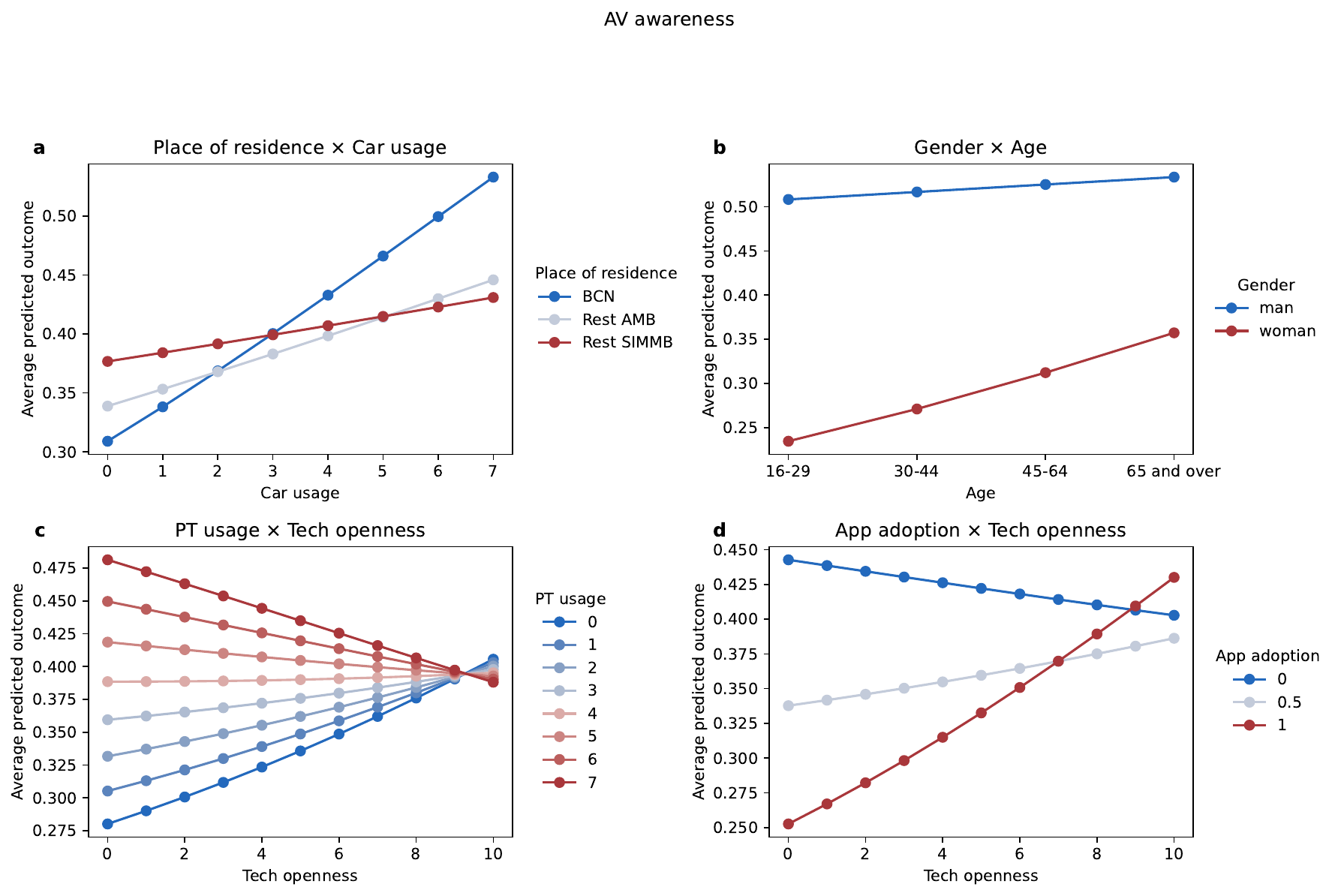}
  \end{center}
\caption{\textbf{Interaction effects for AV awareness.} Detailed effects between significant interactions identified for AV awareness. The interactions are described by showing the change in the outcome variable as a function of the values of the selected predictors.}
  \label{fig:interactions_v32}
\end{figure}

\begin{figure}[!htbp]
  \begin{center}
  \includegraphics[width=0.75\textwidth]{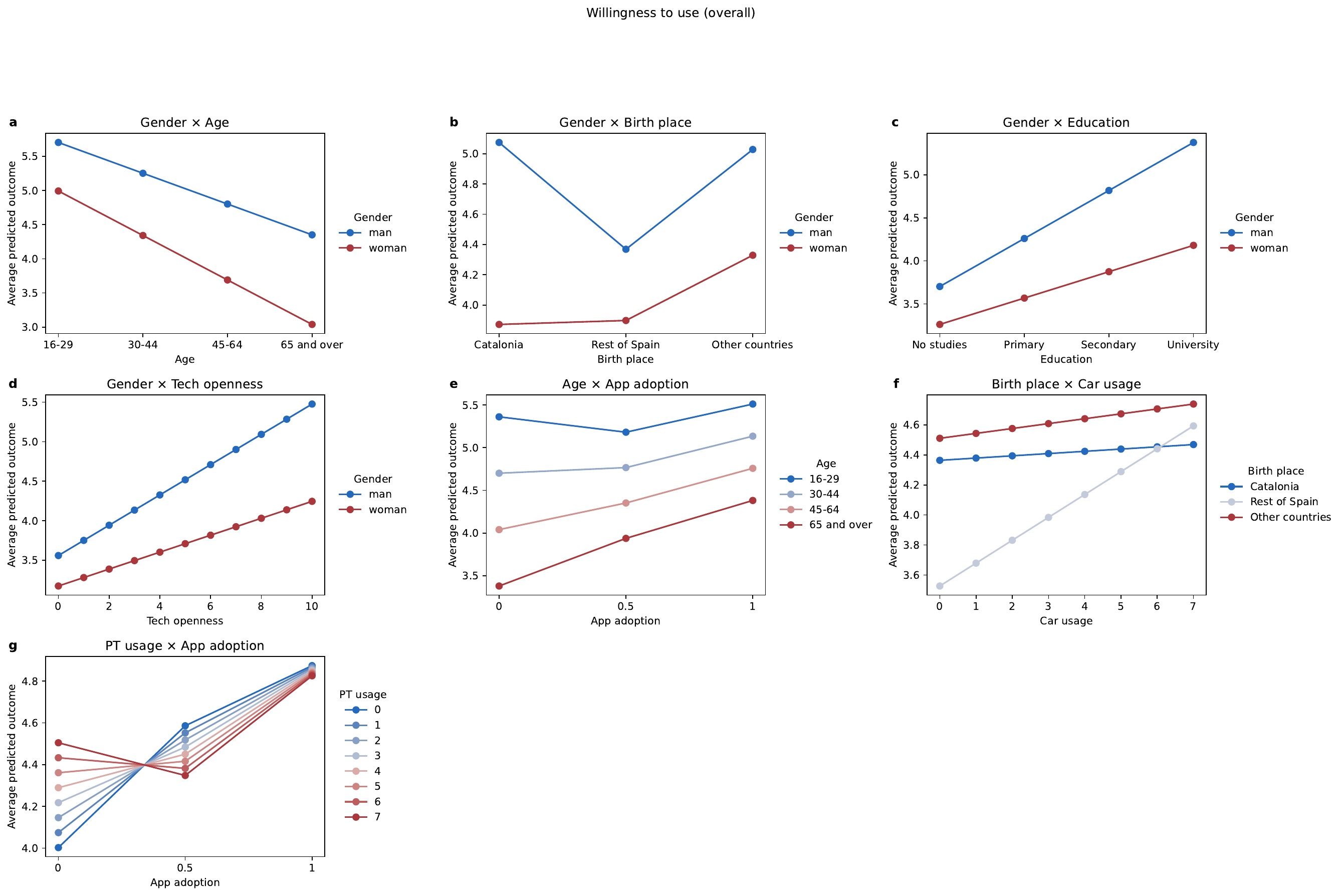}
  \end{center}
\caption{\textbf{Interaction effects for AV acceptance.} Detailed effects between significant interactions identified for AV acceptance. The interactions are described by showing how the outcome variable changes as a function of the selected predictors.}
  \label{fig:interactions_v33}
\end{figure}

\begin{figure}[!htbp]
  \begin{center}
  \includegraphics[width=0.75\textwidth]{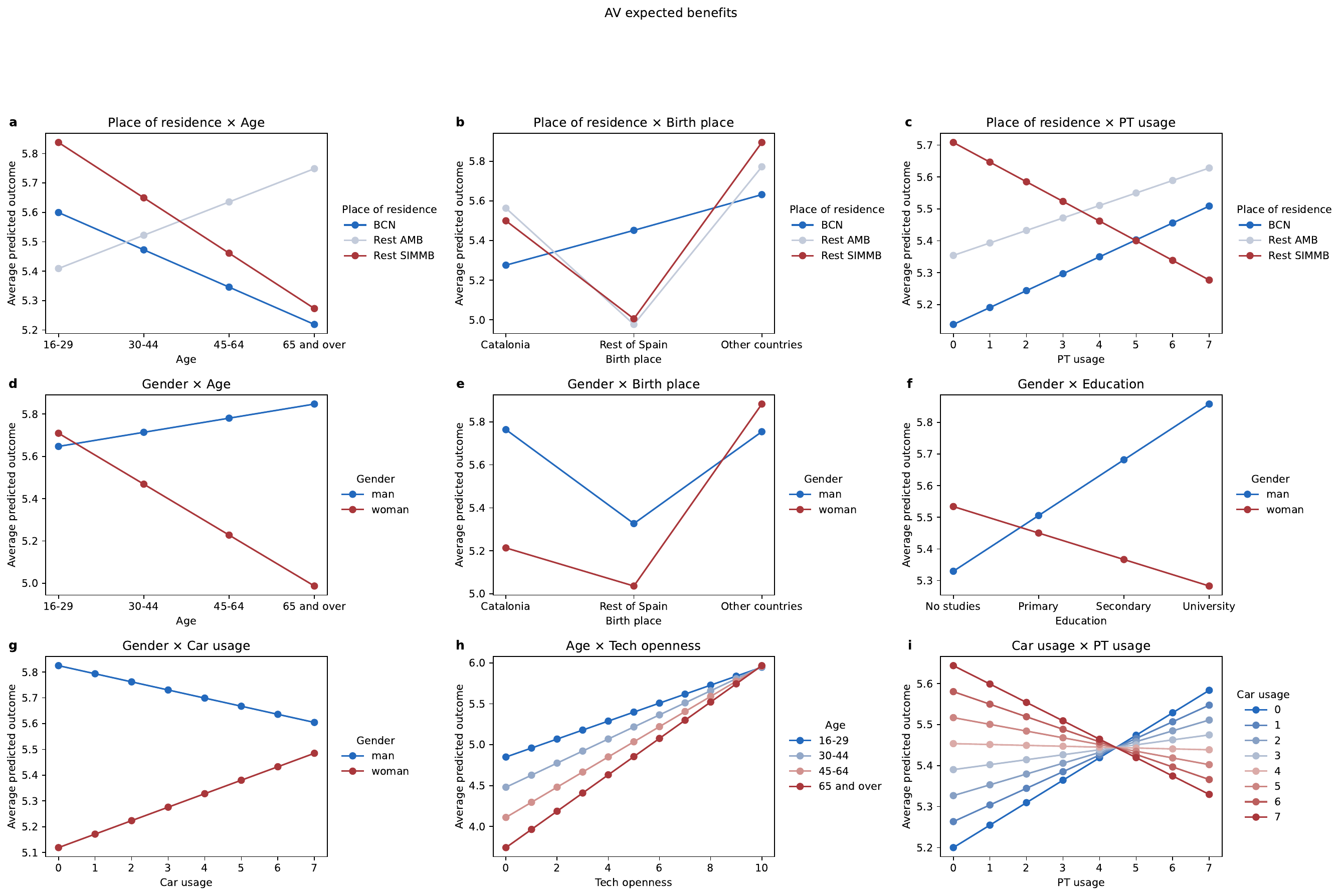}
  \end{center}
\caption{\textbf{Interaction effects for AV expected benefits.} Detailed effects between significant interactions identified for AV expected benefits. The interactions are described by showing the change in the outcome variable as a function of the selected predictors.}
  \label{fig:interactions_v34}
\end{figure}

We report in Figs.~\ref{fig:interactions_v32}--\ref{fig:interactions_v34} the predicted outcomes for the significant pairwise interactions in the GLMs for awareness, overall acceptance, and expected benefits. The two plotted variables are set to the values shown, all other covariates keep each respondent's observed values, and predictions are averaged over the sample. 

For awareness, the gender gap is largest among the youngest respondents and decreases with age. The association with car usage is stronger in Barcelona than elsewhere, while tech openness is more strongly associated with awareness among respondents who rarely use public transport.

For acceptance, the gender gap increases with age, education and tech openness, and is largest among respondents born in Catalonia. App adoption is associated with higher acceptance, especially among older respondents. Car usage is also associated with higher acceptance among respondents born in the rest of Spain, but has little association among those born in Catalonia.

For expected benefits, women report lower benefits than men only among older and more educated respondents. Among the youngest respondents and those with no formal education, the gender gap is small or reversed. The gender gap is also smaller for women born in the rest of Spain and reverses for those born in other countries, who report slightly higher benefits than men. Associations with public transport use, car usage, and tech openness also vary by place of residence, public transport use, and age.

\clearpage

\subsection{Variance partition across intersectional strata (MAIHDA): full results}\label{sec:maihda_results_appendix}

Tables~\ref{tab:maihda_regression_V32_W2}--\ref{tab:maihda_regression_V34} report the MAIHDA models for awareness, acceptance and expected benefits. Model 1a is the empty model, Model 1b adds the four sociodemographic variables as main effects, and Model 1c adds the behavioural controls. The variance partition coefficient (VPC) is the share of outcome variance between the 87 strata, and the proportional change in variance (PCV) is the share of the empty-model strata variance explained by each model.

Table~\ref{tab:maihda_regression_V32_W2} shows that 11.05\% of the variance in awareness lies between strata (Model 1a). Gender, age, birthplace and education reduce this share to 1.27\% (Model 1b), and the behavioural controls to 1.14\% (Model 1c). Women are 23 percentage points less likely to be aware of autonomous vehicles than men, and people born outside Spain are 13 points less likely than those born in Catalonia. Each higher education level adds 10 points, and age has a small positive effect. Only the public transport rating among the controls has a small significant effect.

Table~\ref{tab:maihda_regression_V33} shows that 12.39\% of the variance in acceptance lies between strata (Model 1a). Gender, age, birthplace and education reduce this share to 0.14\% (Model 1b), and the behavioural controls to 0.09\% (Model 1c). Women score 1.04 points lower than men, and each higher age category lowers the score by 0.66 points. Each higher education level adds 0.45 points, and people born outside Spain score 0.69 points higher than those born in Catalonia. Public transport use and rating, technology openness and high app adoption are all positively associated with acceptance. Differences between groups are therefore almost entirely additive.

Table~\ref{tab:maihda_regression_V34} shows that 3.99\% of the variance in expected benefits lies between strata (Model 1a). Gender, age, birthplace and education reduce this share to 1.08\% (Model 1b), and the behavioural controls to 0.90\% (Model 1c). Women score 0.39 points lower than men, each higher age category lowers the score by 0.19 points, and people born outside Spain score 0.75 points higher than those born in Catalonia. Education has no effect. Technology openness, public transport rating and app adoption are positively associated with expected benefits, while public transport use is not. Unlike for awareness and acceptance, some between-strata variance remains (strata variance: 0.061, 95\% CI 0.037 to 0.085), so the strata differ slightly beyond the additive effects.

\begin{table}
\centering
\caption{MAIHDA models for Awareness (gender $\times$ age $\times$ birthplace $\times$ education strata).}
\label{tab:maihda_regression_V32_W2}
\begin{tabular}{ll ccc}
\toprule
 & & \shortstack{Model 1a\\\footnotesize Without main effects} & \shortstack{Model 1b\\\footnotesize With main effects} & \shortstack{Model 1c\\\footnotesize With main effects\\\footnotesize and controls} \\
\midrule
\textit{Fixed effects} & & & & \\
Gender & man & -- & =ref & =ref \\
 & woman & -- & -0.23$^{*}$ [-0.27, -0.19] & -0.23$^{*}$ [-0.27, -0.19] \\
Age (linear, per category) &  & -- & 0.02$^{*}$ [0.00, 0.04] & 0.02$^{*}$ [0.00, 0.04] \\
Birth place & Catalonia & -- & =ref & =ref \\
 & Rest of Spain & -- & -0.01 [-0.06, 0.05] & -0.01 [-0.06, 0.05] \\
 & others & -- & -0.13$^{*}$ [-0.18, -0.08] & -0.12$^{*}$ [-0.16, -0.07] \\
Education (linear, per level) &  & -- & 0.10$^{*}$ [0.08, 0.12] & 0.10$^{*}$ [0.07, 0.12] \\
PT usage (linear) &  & -- & -- & 0.00 [-0.00, 0.01] \\
App adoption & low & -- & -- & =ref \\
 & mid & -- & -- & -0.03 [-0.07, 0.00] \\
 & high & -- & -- & -0.02 [-0.06, 0.01] \\
PT rating (linear) &  & -- & -- & -0.01$^{*}$ [-0.01, -0.00] \\
Tech openness (linear) &  & -- & -- & -0.00 [-0.01, 0.00] \\
\midrule
\textit{Random effects} & & & & \\
Strata variance & & 0.027 [0.002, 0.051] & 0.003 [0.000, 0.008] & 0.002 [0.000, 0.007] \\
Residual variance & & 0.214 & 0.214 & 0.214 \\
\midrule
\textit{Summary statistics} & & & & \\
VPC (\%) & & 11.05 & 1.27 & 1.14 \\
PCV vs. empty (\%) & & =ref & 89.63 & 90.71 \\
\bottomrule
\end{tabular}
\begin{flushleft}
\footnotesize
$^{*}$ significant at $p<0.05$ (Wald test on the fixed-effect coefficient). =ref: reference category for that model. -- : term not included in that model.\\
Age and education are ordinal predictors fit linearly (coefficient = effect of a one-category/one-level increase); gender, birth place and app adoption are categorical, coded against the listed reference category. Strata-variance 95\% CI is a Wald approximation from the random-effect variance's standard error (REML), clipped at 0.\\
\end{flushleft}
\end{table}

\begin{table}
\centering
\caption{MAIHDA models for Acceptance (gender $\times$ age $\times$ birthplace $\times$ education strata).}
\label{tab:maihda_regression_V33}
\begin{tabular}{ll ccc}
\toprule
 & & \shortstack{Model 1a\\\footnotesize Without main effects} & \shortstack{Model 1b\\\footnotesize With main effects} & \shortstack{Model 1c\\\footnotesize With main effects\\\footnotesize and controls} \\
\midrule
\textit{Fixed effects} & & & & \\
Gender & man & -- & =ref & =ref \\
 & woman & -- & -1.04$^{*}$ [-1.24, -0.84] & -1.08$^{*}$ [-1.28, -0.89] \\
Age (linear, per category) &  & -- & -0.66$^{*}$ [-0.76, -0.57] & -0.57$^{*}$ [-0.67, -0.48] \\
Birth place & Catalonia & -- & =ref & =ref \\
 & Rest of Spain & -- & -0.24 [-0.52, 0.05] & -0.34$^{*}$ [-0.61, -0.06] \\
 & others & -- & 0.69$^{*}$ [0.45, 0.92] & 0.29$^{*}$ [0.05, 0.53] \\
Education (linear, per level) &  & -- & 0.45$^{*}$ [0.33, 0.56] & 0.45$^{*}$ [0.34, 0.57] \\
PT usage (linear) &  & -- & -- & 0.05$^{*}$ [0.02, 0.08] \\
App adoption & low & -- & -- & =ref \\
 & mid & -- & -- & 0.20 [-0.03, 0.42] \\
 & high & -- & -- & 0.51$^{*}$ [0.28, 0.74] \\
PT rating (linear) &  & -- & -- & 0.11$^{*}$ [0.07, 0.15] \\
Tech openness (linear) &  & -- & -- & 0.15$^{*}$ [0.11, 0.18] \\
\midrule
\textit{Random effects} & & & & \\
Strata variance & & 1.306 [1.130, 1.482] & 0.013 [0.000, 0.027] & 0.008 [0.000, 0.020] \\
Residual variance & & 9.236 & 9.246 & 8.919 \\
\midrule
\textit{Summary statistics} & & & & \\
VPC (\%) & & 12.39 & 0.14 & 0.09 \\
PCV vs. empty (\%) & & =ref & 98.98 & 99.37 \\
\bottomrule
\end{tabular}
\begin{flushleft}
\footnotesize
$^{*}$ significant at $p<0.05$ (Wald test on the fixed-effect coefficient). =ref: reference category for that model. -- : term not included in that model.\\
Age and education are ordinal predictors fit linearly (coefficient = effect of a one-category/one-level increase); gender, birth place and app adoption are categorical, coded against the listed reference category. Strata-variance 95\% CI is a Wald approximation from the random-effect variance's standard error (REML), clipped at 0.\\
\end{flushleft}
\end{table}

\begin{table}
\centering
\caption{MAIHDA models for Expected benefits (gender $\times$ age $\times$ birthplace $\times$ education strata).}
\label{tab:maihda_regression_V34}
\begin{tabular}{ll ccc}
\toprule
 & & \shortstack{Model 1a\\\footnotesize Without main effects} & \shortstack{Model 1b\\\footnotesize With main effects} & \shortstack{Model 1c\\\footnotesize With main effects\\\footnotesize and controls} \\
\midrule
\textit{Fixed effects} & & & & \\
Gender & man & -- & =ref & =ref \\
 & woman & -- & -0.39$^{*}$ [-0.62, -0.16] & -0.37$^{*}$ [-0.58, -0.16] \\
Age (linear, per category) &  & -- & -0.19$^{*}$ [-0.30, -0.08] & -0.14$^{*}$ [-0.25, -0.03] \\
Birth place & Catalonia & -- & =ref & =ref \\
 & Rest of Spain & -- & -0.08 [-0.39, 0.23] & -0.16 [-0.45, 0.14] \\
 & others & -- & 0.75$^{*}$ [0.47, 1.02] & 0.35$^{*}$ [0.08, 0.61] \\
Education (linear, per level) &  & -- & -0.03 [-0.17, 0.10] & -0.01 [-0.14, 0.12] \\
PT usage (linear) &  & -- & -- & -0.01 [-0.04, 0.02] \\
App adoption & low & -- & -- & =ref \\
 & mid & -- & -- & 0.25$^{*}$ [0.05, 0.45] \\
 & high & -- & -- & 0.52$^{*}$ [0.31, 0.73] \\
PT rating (linear) &  & -- & -- & 0.16$^{*}$ [0.12, 0.19] \\
Tech openness (linear) &  & -- & -- & 0.18$^{*}$ [0.15, 0.21] \\
\midrule
\textit{Random effects} & & & & \\
Strata variance & & 0.296 [0.235, 0.358] & 0.078 [0.051, 0.105] & 0.061 [0.037, 0.085] \\
Residual variance & & 7.138 & 7.142 & 6.716 \\
\midrule
\textit{Summary statistics} & & & & \\
VPC (\%) & & 3.99 & 1.08 & 0.90 \\
PCV vs. empty (\%) & & =ref & 73.61 & 79.40 \\
\bottomrule
\end{tabular}
\begin{flushleft}
\footnotesize
$^{*}$ significant at $p<0.05$ (Wald test on the fixed-effect coefficient). =ref: reference category for that model. -- : term not included in that model.\\
Age and education are ordinal predictors fit linearly (coefficient = effect of a one-category/one-level increase); gender, birth place and app adoption are categorical, coded against the listed reference category. Strata-variance 95\% CI is a Wald approximation from the random-effect variance's standard error (REML), clipped at 0.\\
\end{flushleft}
\end{table}

\end{document}